%% file: main.tex
\documentclass[aps,prx,reprint,superscriptaddress,longbibliography,amsmath,amssymb]{revtex4-2}

\usepackage[utf8]{inputenc}
\usepackage[T1]{fontenc}
\usepackage{textcomp}
\usepackage{lmodern}
\usepackage{bm}
\usepackage{graphicx}
\usepackage{xcolor}
\usepackage[colorlinks=true,linkcolor=blue!50!black,citecolor=blue!50!black,urlcolor=blue!50!black]{hyperref}

\graphicspath{{figures/}}

\newcommand{\coderepo}{\url{https://github.com/tqmatter/radqp}}
\newcommand{\Inf}{\mathcal{I}}
\newcommand{\Area}{\mathcal{A}}
\newcommand{\dd}{\mathrm{d}}
\newcommand{\sr}{r}                    
\newcommand{\bsr}{\mathbf r}           
\newcommand{\rc}{R_c}                  
\newcommand{\az}{\varphi}              
\newcommand{\SiMOS}{Si~MOS}
\newcommand{\SiGe}{Si/SiGe}

\input{numbers}

\begin{document}

\title{Trapped charge from ionizing radiation in silicon spin-qubit devices}

\author{Zackary White}
\affiliation{Department of Physics, Institute for Materials Science, University of Connecticut, Storrs, Connecticut 06269, USA}

\author{Evan Wilson}
\affiliation{Department of Physics, University of Connecticut, Storrs, Connecticut 06269, USA}

\author{Alexander V. Balatsky}
\affiliation{Department of Physics, Institute for Materials Science, University of Connecticut, Storrs, Connecticut 06269, USA}
\affiliation{Nordita, KTH Royal Institute of Technology and Stockholm University, Hannes Alfv\'ens v\"ag 12, SE-106 91 Stockholm, Sweden}
\affiliation{Doublet Labs, New Mexico, USA}

\date{\today}

\begin{abstract}
Ionizing radiation generates electrons and holes in a silicon substrate. Carriers trapped near a quantum dot can shift the resonance frequency of a spin qubit long after the initial radiation event. We use Geant4 and G4CMP to calculate the spatial distribution of carriers reaching the device surface and investigate how trapped charge affects the resonance frequency, exchange coupling, and charge stability in \SiMOS{} and \SiGe{} devices. At a constant dose rate, the mean infidelity initially increases linearly with time. In the dilute, far-field regime, the upper quantiles of the infidelity distribution grow approximately as $t^3$ in \SiMOS{} and $t^4$ in \SiGe{}. We define the threshold dose as the absorbed dose at which a given fraction of qubits exceeds a specified infidelity. The threshold dose provides a benchmark for comparing the susceptibility of spin-qubit devices to radiation-induced trapped charge. We demonstrate its use by characterizing single qubits, exchange gates, and surface-code patches in \SiMOS{} and \SiGe{} reference devices. 

\end{abstract}

\maketitle

\section{Introduction}\label{sec:intro}

\begin{figure}[t]
  \centering
  \includegraphics[width=\columnwidth]{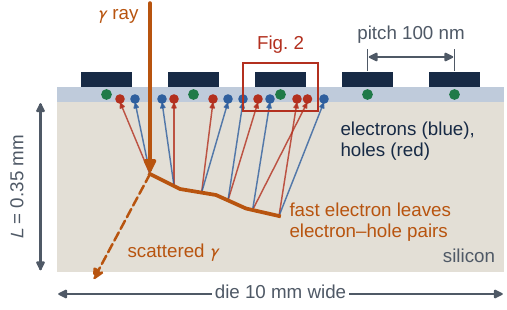}
  \caption{How a gamma ray leaves trapped charge in the qubit layer (cross-section, not to scale). A gamma ray (solid orange arrow) enters the 0.35~mm silicon die perpendicular to its top face, interacts, and leaves (dashed), usually without a second interaction. The fast electron (orange line) creates electron--hole pairs along its track, and the electrons (blue) and holes (red) travel through the field-free crystal until they reach a surface. About half of the tens of thousands of carriers reach the top face, and each of these is counted as trapped charge in the qubit layer (light strip), beneath the gates (dark rectangles) and qubits (green dots). The red box marks the region of Fig.~\ref{fig:geometry}.}
  \label{fig:chip}
\end{figure}

Ionizing radiation is a prominent source of errors in solid-state quantum devices. In superconducting qubits, environmental gamma rays and cosmic-ray muons have been shown to contribute to qubit decoherence~\cite{Vepsalainen2020,Cardani2023}, with reduced radiation-induced effects in underground environments~\cite{Cardani2021,Gusenkova2022}. In large qubit arrays, individual radiation events can produce spatially correlated errors~\cite{McEwen2022,Martinis2021}, as demonstrated through coincident muon detection~\cite{Harrington2025,Li2025} and controlled gamma-ray irradiation~\cite{Larson2025}. Phonons generated by a radiation event propagate through the substrate and can break Cooper pairs in superconducting films, producing excess quasiparticles~\cite{Yelton2024}. Phonon downconversion~\cite{Iaia2022} and gap engineering~\cite{McEwen2024} reduce these effects, although residual correlated error bursts continue to limit logical error rates in real devices~\cite{Google2025}. Radiation-induced changes in offset charge~\cite{Christensen2019,Wilen2021,Bratrud2025} and the reconfiguration of two-level systems~\cite{Thorbeck2023} have also been observed.

Comparatively little work has been done on semiconductor qubits. Semiconductor spin qubits couple to their local electrostatic environment, and fast electrical control requires high sensitivity. Electrons and holes generated by ionizing radiation (\textit{e.g.} gamma rays) can become trapped near quantum dots, modifying the local electric field and shifting the qubit resonance frequency. While phonon bursts eventually fade, trapped charges continue to accumulate while the chip is cold. The accumulation of trapped charge can therefore introduce persistent errors between successive calibrations. Charge trapping is also a well-established mechanism of total-ionizing-dose degradation in conventional MOS electronics~\cite{Oldham2003}.

The buildup of persistent charge means that radiation dose is a natural measure of damage to semiconductor qubits. In this work, we define the \textit{threshold dose}, 
\begin{equation}
D_x(\Inf_*)=\frac{-\ln(1-x)}{\kappa\,Y\rho_{\rm Si}L\,\Area(\Inf_*)},
\label{eq:intro}
\end{equation}
the absorbed dose at which a fraction $x$ of qubits exceeds a given infidelity budget $\Inf_*$. Here, $Y$ is the number of carriers arriving at the device face per unit deposited energy, $\kappa$ is the fraction of carriers that survive and are trapped, and $\rho_{\rm{Si}}$ and $L$ are the density and thickness of the silicon substrate, respectively. The qubit and its operation enter only through the damage area, $\Area(\Inf_*)$, the area around a qubit within which a single trapped charge causes the error budget to be exceeded (Sec.~\ref{sec:benchmarks}). The threshold dose can therefore be evaluated for other devices and operations than the ones considered in this work. 

The threshold dose serves as a common figure of merit for radiation damage in semiconductor qubit devices. In this work, we use it to establish a quantitative link from deposited radiation energy to qubit gate errors. To do so, we use Geant4~\cite{Geant4_2003,Geant4_2016} and G4CMP~\cite{G4CMP2023} to simulate a radiation strike on a semiconductor spin qubit device. We follow the transport of simulated carriers from the substrate to the device face, and then calculate the qubit response. We apply the threshold dose as a benchmark to single-qubit gate operations, two-qubit exchange operations, and multi-qubit code patches for \SiMOS{} and \SiGe{} reference devices. Proposals for space-based data centers~\cite{Aguera2025Orbit} and the development of satellite-based quantum communication~\cite{Yin2017Space} have drawn attention to the effects of prolonged radiation exposure on devices in orbit, and we also discuss some of the implications for these effects on semiconductor qubits in comparison to conventional electronics. 

In parallel with this work, recent experiments have observed radiation-induced charge accumulation and correlated charge-sensor shifts in \SiGe{} devices~\cite{Lou2026Charge}. There, the authors experimentally measure charge sensors in one \SiGe{} device, showing where charge is likely trapped, its sign, and its saturation over time. That research complements our work, which takes the depth and sign of trapped charges as inputs and uses them to predict qubit errors. Related effects have also been observed without a radiation source. Optical illumination of \SiGe{} devices shifts their threshold voltages through charge trapped near their oxide interface layer~\cite{Wolfe2024}. Laser pulses absorbed in the substrate produce discrete charge jumps in nearby quantum dots, which can be correlated between two dots~\cite{Coe2026}. Long-term measurements of spin-qubit frequencies have also shown jumps of the kind that trapped charge would produce~\cite{Record912days}, although the origin of jumps in that research has not been identified. These observations involve the same mechanism that we consider here. 

This paper is organized as follows. Section~\ref{sec:model} describes the carrier transport simulations and the response of the qubits to trapped charge. Section~\ref{sec:benchmarks} derives the threshold dose. Section~\ref{sec:results} applies the threshold dose to single qubits, exchange gates, and code patches, and discusses the main uncertainties. Section~\ref{sec:conclusion} provides concluding remarks. The appendices give details of the electrostatics of the gate stack (Appendix~\ref{app:electrostatics}), the damage area and code patches (Appendix~\ref{app:arealaw}), exchange gates (Appendix~\ref{app:exchange}), and the full model and its verification (Appendix~\ref{app:verification}). Appendix~\ref{app:electronics} compares these results with radiation damage in conventional electronics. 

\section{Model}\label{sec:model}

\subsection{Devices}

\begin{figure*}[t]
  \centering
  \includegraphics[width=\textwidth]{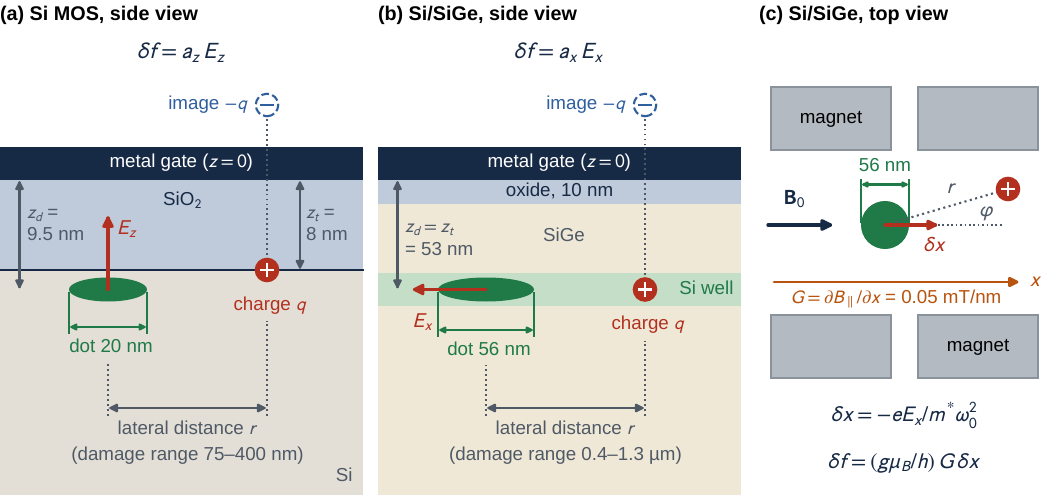}
  \caption{Geometry of the top tens of nanometers of the two devices. Vertical and lateral dimensions are labeled but not drawn to scale. The dot widths, 20~nm (\SiMOS) and 56~nm (\SiGe), are twice the encounter radii of Appendix~\ref{app:verification}, and the damage range is the largest lateral distance $r$ at which one charge exceeds a budget between $10^{-2}$ and $10^{-6}$. (a) \SiMOS: metal gate at $z=0$ held at fixed potential, 8~nm SiO$_2$ ($\varepsilon=3.9$) over silicon ($\varepsilon=11.7$). The dot (green) lies at $z_d=9.5$~nm, 1.5~nm below the interface; a trapped charge $q$ (red) sits on the interface at $z_t=8$~nm and lateral distance $r$, with its image $-q$ above the gate plane (dashed). The vertical field $E_z$ at the dot shifts the frequency by $\delta f=a_zE_z$. (b) \SiGe: 10~nm oxide ($\varepsilon=9$) over SiGe ($\varepsilon=13$); the dot lies in the silicon well at 53~nm and, as a reference case, the trapped charge in the same plane (no buffer layer is modeled). The in-plane field $E_x$ along the micromagnet gradient shifts the frequency by $\delta f=a_xE_x$. (c) Top view of the \SiGe{} dot: $\mathbf B_0$ along $x$, micromagnet gradient $G=\partial B_\parallel/\partial x$. The field of a charge at distance $r$ and azimuth $\varphi$ displaces the electron by $\delta x=-eE_x/m^*\omega_0^2$, which changes its Zeeman frequency by $(g\mu_B/h)\,G\,\delta x$.}
  \label{fig:geometry}
\end{figure*}

We consider \SiMOS{} and \SiGe{} qubit layers on a $10\times10\times0.35$~mm$^3$ silicon substrate. In the \SiMOS{} geometry, the electron is located at a depth $z_d=9.5$~nm, with charge trapped at the Si/SiO$_2$ interface at $z_t=8$~nm. The qubit couples to the vertical electric field through interface spin--orbit coupling, characterized by the Stark coefficient $a_z$. In the reference \SiGe{} geometry, the electron and trapped charge are located in the quantum well at a depth of 53~nm, and the qubit couples to the in-plane electric field through the micromagnet gradient, characterized by $a_x$. The device geometries are illustrated in Fig.~\ref{fig:geometry}. The reference \SiGe{} geometry neglects the buffer layer and heterostructure losses. The effects of alternative trapping depths are discussed in Sec.~\ref{sec:depth}.

In \SiMOS{}, the gate field $F$ confines the electron near the Si/SiO$_2$ interface. The broken inversion symmetry at the interface gives rise to Rashba and Dresselhaus spin--orbit coupling~\cite{Ferdous2018,Tanttu2019}. The resulting effective $g$-factor depends on the electron confinement and the vertical electric field. An additional field $E_z$ produced by a trapped charge therefore modifies the qubit frequency $f=g\mu_BB/h$:
\begin{equation}
\delta f=a_zE_z,\qquad a_z=\frac{\mu_BB}{h}\,\frac{\partial g}{\partial E_z}.
\label{eq:az_def}
\end{equation}
Veldhorst et al.~\cite{Veldhorst2014} measured the qubit frequency as a function of the gate field and found a quadratic dependence, $f(F)=f_0\big(1+\eta_2F^2\big)$, with $\eta_2=2.2$~nm$^2$/V$^2$ at $B=1.4$~T ($f_0=39.2$~GHz). A trapped charge changes the field by $E_z\ll F$, so linearizing about the operating field gives
\begin{equation}
a_z=\frac{\partial f}{\partial F}=2\eta_2Ff_0=2\eta_2F\,\frac{g\mu_BB}{h},
\label{eq:az}
\end{equation}
which is \azval~MHz per MV/m at $F\approx26$~MV/m and \azrange~MHz per MV/m over 15--35~MV/m. The coefficient is proportional to $B$ and depends on the in-plane direction of $\mathbf B$ through the Rashba and Dresselhaus parts of the $g$-tensor: it is largest for $\mathbf B$ along [110], the direction of the measurement~\cite{Veldhorst2015}, and is expected to vanish near [100] (Appendix~\ref{app:stark}). Our value therefore lies close to the maximum over field directions, assuming both parts have a similar dependence on vertical field. 

In \SiGe{}, an in-plane electric field $E_x$ displaces the electron by $\delta x=-eE_x/m^*\omega_0^2$ within its harmonic confinement [Fig.~\ref{fig:geometry}(c)]. The micromagnet gradient $G=\partial B_\parallel/\partial x$ produces a corresponding change $G\delta x$ in the local magnetic field. Up to the overall sign of the coupling, the resulting frequency shift is
\begin{equation}
\delta f=a_xE_x,\qquad a_x=\frac{g\mu_B}{h}\,\frac{G\,e}{m^*\omega_0^2}=\axval~\text{Hz per V/m}
\label{eq:ax}
\end{equation}
for $G=0.05$~mT/nm, $\hbar\omega_0=1$~meV, $m^*=0.19\,m_e$, and $g=2$, where $G$ and $\hbar\omega_0$ are assumed representative values. Because $a_x\propto G/\omega_0^2$, it varies considerably between devices. For example, an orbital energy of 2~meV instead of 1~meV lowers it by a factor of four, and a stronger micromagnet gradient raises it. Its value can therefore span roughly an order of magnitude across devices, and the threshold dose scales as $a_x^{-1/2}$ (Sec.~\ref{sec:benchmarks}). In \SiGe{} the micromagnet generally also has a gradient $\partial B_\parallel/\partial y$; the damage lobes then align with the gradient vector, and the damage area is unchanged if $G$ is taken as $|\nabla B_\parallel|$.

\begin{table*}[t]
\centering
\caption{Devices and inputs. Pairs are \SiMOS{} / \SiGe. The geometry, including qubit pitch, operation, budget, and temperature are assumed representative values. Other uncited values are calculated as described in the text.}
\label{tab:setup}
\small
\setlength{\tabcolsep}{4pt}
\begin{ruledtabular}
\begin{tabular}{p{.30\linewidth}p{.57\linewidth}}
Quantity & Value \\ \hline
Die & Si, $10\times10\times0.35$ mm$^3$ \\
Dot depth $z_d$ & 9.5 nm / 53 nm \\
Trap plane $z_t$ & 8 nm (Si/SiO$_2$ interface) / 53 nm (well plane) \\
Gate stack & 8 nm SiO$_2$ ($\varepsilon=3.9$) / 10 nm oxide ($\varepsilon=9$) over SiGe ($\varepsilon=13$) \\
Stark coefficient & $a_z=\azval$ MHz per MV/m~\cite{Veldhorst2014} / $a_x=\axval$ Hz per V/m \\
Operation and budget & 1\,\textmu s idle; $\Inf_*=\Istar$ \\
Carrier arrivals per eV, $Y$ & \Yval{} (electrons and holes at the device face) \\
Dose rate & \doseground{} mrad/day (ground, indoor, gammas only~\cite{UNSCEAR2000}) \\
Trapped-charge accumulation $\dot n$ & \ndotground{} charges per \textmu m$^2$ per day (ground, no losses) \\
Temperature & 100 mK \\
\end{tabular}
\end{ruledtabular}
\end{table*}

\subsection{Charge trapping}

We simulate gamma strikes with Geant4~\cite{Geant4_2003,Geant4_2016} and follow the charge carriers with G4CMP~\cite{G4CMP2023} in a bare die of natural silicon, $10\times10\times0.35$~mm$^3$, without gates, oxide, or heterostructure layers. Monoenergetic gamma rays enter perpendicular to the top face at five energies: 30~keV (photoabsorption), 200~keV, 662~keV (the $^{137}$Cs line), 2615~keV (the strongest line of the thorium chain), and 15~MeV (where pair production becomes comparable to Compton scattering). G4CMP converts every energy deposit into electron--hole pairs and follows a sample of carriers until they reach a surface. Applied electric field, as well as trapping and recombination in the bulk, are neglected, and every surface absorbs a carrier on its first contact. For each sampled carrier, we record its sign, its creation point, and the position and time at which it first reaches the top face. To save computing time, one carrier in 20 is simulated, and the others are reconstructed statistically (Appendix~\ref{app:verification}). Appendix~\ref{app:simdetails} gives the physics lists, event numbers, and tests of the beam geometry. Averaging the results for incidence from above and below at 662~keV gives a $Y$ about 5\% higher than normal incidence from above, which we take as an estimate for an isotropic field. 

A gamma ray crossing the die interacts with probability
\begin{equation}
P_{\rm int}=1-e^{-\mu(E)L},
\label{eq:Pint}
\end{equation}
where $\mu(E)$ is the attenuation coefficient of silicon and $L=0.35$~mm. At 30~keV, $P_{\rm int}=11\%$, and photoabsorption gives nearly the full energy (28~keV on average) to a photoelectron that stops within $\sim$10\,\textmu m. Above $\sim$60~keV a single Compton scattering deposits part of the energy and the gamma ray leaves: $P_{\rm int}=0.6\%$ at 662~keV with $\sim$130~keV deposited on average, some recoil electrons leaving the die, and 0.3\% at 2.6~MeV and 0.2\% at 15~MeV, where pair production becomes comparable. The interactions are therefore spread almost uniformly through the depth of the die.

The fast electron ionizes along its track. A deposit $E_{\rm dep}$ creates $N_{eh}$ electron--hole pairs and gives the fraction $f_{\rm ph}$ of its energy to phonons,
\begin{equation}
N_{eh}=\frac{E_{\rm dep}}{\varepsilon},\qquad f_{\rm ph}=1-\frac{E_g}{\varepsilon}=0.69,
\label{eq:Neh}
\end{equation}
with $\varepsilon=3.81$~eV per pair in the simulation ($\sim$3.7~eV measured at low temperature~\cite{Canali1972}), \textit{i.e.}\ \pairsperkeV{} pairs per keV, and $E_g=1.17$~eV. The energy above the gap is shed as phonons within $\sim$50~ps and $\sim$10\,\textmu m of the creation point. We leave the discussion of phonon effects on spin qubits to future work.

G4CMP propagates carriers independently, with velocities of 9--11~km/s and changes in propagation direction associated with phonon emission. Depending on the incident gamma-ray energy, 42--49\% of the carriers of each sign reach the device-facing surface. This fraction decreases slightly with increasing gamma-ray energy due to the forward propagation of energetic recoil electrons (Appendix~\ref{app:simdetails}).

We define the carrier arrival yield $Y$ as the number of electrons and holes reaching the device-facing surface per unit deposited energy. The effective trapped-charge yield is $\kappa Y$, where $\kappa$ accounts for charge losses and retention. The arrival yield follows from the pair creation energy and the fraction of carriers reaching the device face,
\begin{equation}
Y=\frac{2f_{\rm top}}{\varepsilon}.
\label{eq:Y}
\end{equation}
Here, $f_{\rm top}$ is the fraction of carriers reaching the device-facing surface, and the factor of two accounts for electrons and holes. Across the five simulated gamma-ray energies, $Y$ ranges from 0.228 to 0.255~eV$^{-1}$, with a combined value of 0.240~eV$^{-1}$. For a sufficiently thin substrate with approximately symmetric carrier transport, $f_{\rm top}\approx1/2$, yielding $Y\approx1/\varepsilon$. For the analytical estimates we use a single representative yield, $Y=\Yval$~eV$^{-1}$, about 2\% above the averaged value. The event-resolved calculations retain the arrival distribution at each simulated energy. We take $\kappa=1$ for the idealized full-retention case.

Carriers travel a median 220--330\,\textmu m laterally before arriving at the device top face, so we treat the charges of one strike as landing independently on the scale of a qubit (a large code patch can still collect several charges from one strike, as discussed in Appendix~\ref{app:verification}). Their median arrival time is 30--44~ns for electrons and 36--51~ns for holes, rising with gamma energy from 30~keV to 15~MeV, and 99\% arrive within 0.8\,\textmu s.

The transport model neglects bulk recombination, trapping, and device-specific electric fields. These processes can modify both the number and spatial distribution of carriers reaching the qubit layer. We therefore treat the effective retention fraction $\kappa$ as a model parameter and examine the sensitivity of the results to charge losses in Sec.~\ref{sec:survival}. Predictions of spatial correlations additionally depend on the carrier arrival distribution and the device geometry.

We use a ground-level dose rate of \doseground~mrad/day, the UNSCEAR world-average indoor absorbed dose rate in air from terrestrial gamma rays, 84~nGy/h~\cite{UNSCEAR2000}. The dose in silicon is
\begin{equation}
\dot D_{\rm Si}=\dot D_{\rm air}\sum_Ef_E\,R(E),
\label{eq:DSi}
\end{equation}
where $f_E$ is the fraction of the air kerma carried by photons of energy $E$ and $R(E)$ the ratio of the mass energy-absorption coefficients of silicon and air~\cite{NISTXray}. Where Compton scattering dominates, above $\sim$200~keV, $R$ is close to 1, and we take $\dot D_{\rm Si}=\dot D_{\rm air}$; a low-energy photon component and cosmic-ray muons, which we do not simulate, shorten the times by the factors of Table~\ref{tab:systematics}. This dose rate deposits $\dot D\rho_{\rm Si}L\approx12$~keV per second in each cm$^2$ of a 0.35~mm die and accumulates $\dot n=Y\dot D\rho_{\rm Si}L=\ndotground$ charges per \textmu m$^2$ per day.

\subsection{Qubit response}

We model the qubit as the spin of an electron in the lower valley of a quantum dot. The electric-field dependence of the qubit splitting is described by the Stark coefficients introduced above. The validity of this reduced description is examined using the extended model in Appendix~\ref{app:verification}.

Once the carriers have settled, within about a microsecond of a strike, each trapped charge shifts the electric field at every dot. The qubit frequency shifts by $\delta f=a_zE_z$ (\SiMOS) or $a_xE_x$ (\SiGe), and an idle of duration $\tau$ accumulates the phase $\phi=2\pi\,\delta f\,\tau$, with average gate infidelity
\begin{equation}
\Inf=\tfrac13\left(1-\cos\phi\right)\simeq\phi^2/6.
\label{eq:infidelity}
\end{equation}

We treat all gates as one continuous metal plane at $z=0$ held at fixed potential. The induced charge acts as an image $-q$ mirrored above the plane, and the dielectric layers of Table~\ref{tab:setup} are included by solving Poisson's equation layer by layer, which replaces the single image by a distance-dependent one (Appendix~\ref{app:electrostatics}). In overlapping-gate devices the gaps between electrodes, a few tens of nanometers, are small compared with the 0.1--1\,\textmu m that set the damage areas, so over the gated array the plane is a good approximation. Charge beneath wider gaps or outside the gated array is screened less, and its field decays more slowly than the $\sr^{-3}$ and $\sr^{-4}$ laws derived below (qubits near the edge of the gated array are more exposed).

Far from the dot ($\sr\gg z_d,z_t$) the field takes a simple form (Appendix~\ref{app:electrostatics}). In \SiMOS{} the charge and its image form a vertical dipole of moment $2qz_t$, whose vertical field at the dot falls as $\sr^{-3}$, $E_z=(q/e)\,2C_{\rm ox}z_t/\sr^3$, where $C_{\rm ox}=e/4\pi\varepsilon_0\varepsilon_{\rm ox}$ is set by the oxide permittivity. In \SiGe{} the charge and the dot lie in the same plane, so the image cancels the in-plane field of the charge at leading order and leaves $E_x=-(q/e)\,6C'z_d^2\cos\az/\sr^4$, with $C'=1.06\,C_{\rm Si}$ the far-field constant of the \SiGe{} stack. Here $\az$ is the azimuth from the micromagnet gradient axis, as denoted in Fig.~\ref{fig:geometry}(c). Inserting these expressions into $\phi=2\pi\,\delta f\,\tau$ gives the phase from one charge at lateral distance $\sr$ as
\begin{equation}
|\phi_1(\sr,\az)|=\Big(\frac{\rc}{\sr}\Big)^p|\gamma(\az)|,
\label{eq:phi1}
\end{equation}
with $p=3$ and $\gamma=1$ for \SiMOS{} and $p=4$ and $\gamma=\cos\az$ for \SiGe. Here
\begin{align}
\rc^3&=4\pi a_zC_{\rm ox}z_t\,\tau &&(\text{\SiMOS}),\nonumber\\
\rc^4&=12\pi a_xC'z_d^2\,\tau &&(\text{\SiGe}).
\label{eq:Rc}
\end{align}
We call $\rc$ the Stark range: the distance at which one charge would produce a phase of 1~rad if the far-field form held everywhere. It is $\rc=\rcMOS$~nm for \SiMOS{} and \rcSiGe~nm for \SiGe.

Equation~\eqref{eq:phi1} overestimates the electric field at short distances. In \SiMOS{}, the dielectric enhancement approaches $\varepsilon_{\rm Si}/\varepsilon_{\rm ox}=3$ in the far-field limit, as shown in Fig.~\ref{fig:field}. The exact electrostatic kernels give a single-charge phase error of 1~rad at \rcMOSnear~nm in \SiMOS{} and \rcSiGenear~nm in \SiGe{}, compared with the corresponding far-field values of \rcMOS~nm and \rcSiGe~nm. Numerical calculations use the layered-stack kernels of Eqs.~\eqref{eq:layered_mos} and \eqref{eq:layered_sige}, with the total phase obtained by summing the contributions of all trapped charges. The far-field expressions describe the scaling of the results with Stark coefficient, dose, and time. 

The same charges also shift the electrostatic potential of the dot. A dot that is tunnel-coupled to its reservoir at rate $\Gamma_t$ and operated at a charge-state margin $V_m$, the gate-voltage distance to the nearest charge transition times the plunger lever arm, gains or loses an electron once the shift exceeds $V_{\rm eff}$. The fraction of dots which gain or lose an electron after a time $t$ is
\begin{align}
P_{\rm cs}&=1-\exp\!\big[-\kappa\dot nt\,A_m(V_{\rm eff})\big],\nonumber\\
V_{\rm eff}&\simeq V_m-\frac{k_BT}{e}\ln(\Gamma_tt),
\label{eq:Pcs}
\end{align}
with $A_m$ the area in which one charge shifts the potential by more than $V_{\rm eff}$, as discussed in Appendix~\ref{app:electrostatics}. Charge-state loss requires restoration of the dot occupancy. Carrier encounters at the dot can also change the electron number, but almost exclusively inside the Stark damage area (Appendix~\ref{app:verification}).

\section{Threshold dose}\label{sec:benchmarks}

The spatial distribution of trapped charge produces a distribution of qubit infidelities across the array. We characterize this distribution by the threshold dose $D_x(\Inf_*)$, defined as the absorbed dose at which a fraction $x$ of the qubits exceeds an infidelity $\Inf_*$. Unless otherwise specified, we consider an operation time of $\tau=1$\,\textmu s.

\subsection{Damage area}

We count a qubit as over budget when the magnitude of its accumulated phase exceeds the smallest phase at which Eq.~\eqref{eq:infidelity} reaches $\Inf_*$, 
\begin{equation}
\phi_*=\arccos(1-3\Inf_*)\simeq\sqrt{6\Inf_*}.
\label{eq:phistar}
\end{equation}
Note that the periodicity of Eq.~\eqref{eq:infidelity} produces regions of reduced infidelity near integer multiples of $2\pi$, which are nevertheless counted in the damage area. However, these regions are negligible, accounting for less than 2\% of the damage area even at $\Inf_*=10^{-2}$. We define the damage area as the region in the trapping plane where the phase induced by a single charge satisfies $|\phi_1(\bsr)|\geq\phi_*$:
\begin{equation}
\Area(\Inf_*)=\int\Theta\big(|\phi_1(\bsr)|-\phi_*\big)\,\dd^2\sr.
\label{eq:area}
\end{equation}
Here, $\Theta$ is the Heaviside step function, and the integration extends over the trapping plane. In \SiMOS{} the region is a disk centered on the dot. In \SiGe{} it consists of two lobes along the micromagnet gradient, because the in-plane coupling vanishes perpendicular to it, as shown in Appendix~\ref{app:arealaw} and  Fig.~\ref{fig:nearzones}. Table~\ref{tab:area} lists $\Area$ for budgets between $10^{-6}$ and $10^{-2}$. At $\Inf_*=10^{-4}$, for example, $\Area=\AxMOS$\umsq{} in \SiMOS, a disk of radius \RzMOS~nm, and \AxSiGe\umsq{} in \SiGe, with lobes extending \RzSiGe~nm from the dot.

Trapped charges of both signs land independently and uniformly over the chip with total areal density $n$, so the number of charges within the damage area of a given qubit is Poisson distributed with mean $n\Area$. The probability that a qubit is over budget is then the probability that at least one charge lies within its damage area,
\begin{equation}
P(\Inf_*)=1-e^{-n\Area(\Inf_*)}.
\label{eq:P}
\end{equation}
Equation~\eqref{eq:P} corresponds to a dilute, independent-charge estimate, and neglects qubits pushed over budget by the combined phase of many distant charges, as well as the partial cancellation of a near charge by a nearby charge of opposite sign. Both corrections are of relative order $n\Area/(p-1)\simeq x/(p-1)$ (Appendix~\ref{app:arealaw}) and are therefore small whenever the tolerated fraction $x$ is small. Accumulated simulated strikes, which contain both effects, follow Eq.~\eqref{eq:P} within their sampling noise (Appendix~\ref{app:verification}).

\subsection{Threshold dose \texorpdfstring{$D_x$}{D\_x}}

For a silicon substrate of density $\rho_{\rm Si}$ and thickness $L$, an absorbed dose $D$ produces a trapped-charge density $n=\kappa YD\rho_{\rm Si}L$, where $D$ is expressed in units of energy per unit mass ($1$~rad $=6.24\times10^{13}$~eV/g). Setting $P=x$ in Eq.~\eqref{eq:P} gives the threshold dose
\begin{equation}
D_x(\Inf_*)=\frac{-\ln(1-x)}{\kappa Y\rho_{\rm Si}L\,\Area(\Inf_*)}\simeq\frac{x}{\kappa Y\rho_{\rm Si}L\,\Area(\Inf_*)}.
\label{eq:Dx}
\end{equation}
For a constant absorbed dose rate $\dot D$, the corresponding time is
\begin{equation}
t_x=\frac{D_x}{\dot D}=\frac{1}{\dot D}\times\frac{1}{\kappa Y\rho_{\rm Si}L}\times\frac{-\ln(1-x)}{\Area(\Inf_*)}.
\label{eq:factors}
\end{equation}
The numerical threshold doses reported below assume full charge retention, $\kappa=1$.

\begin{figure}[t]
  \centering
  \includegraphics[width=\columnwidth]{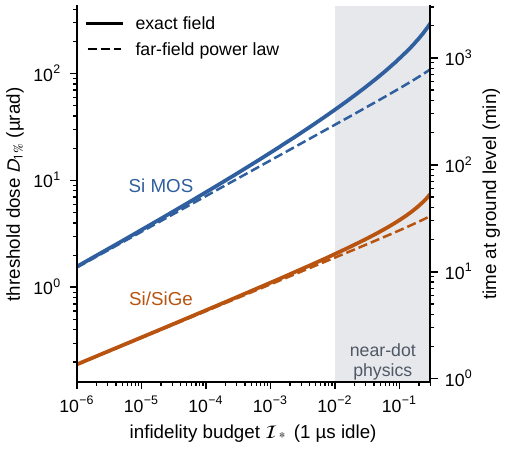}
  \caption{Threshold dose $D_{1\%}$, the dose at which 1\% of qubits exceed an infidelity budget $\Inf_*$ for a 1\,\textmu s idle [Eq.~\eqref{eq:Dx}], computed with the exact gate-stack field for a point dot and assuming that every carrier reaching the device face is trapped. The right axis gives the corresponding time at the ground-level dose rate. Other fractions $x$ follow by scaling with $-\ln(1-x)$. Dashed lines show the far-field power law of Eq.~\eqref{eq:Dxpower}. In the shaded region ($\Inf_*>10^{-2}$) the boundary of the damage area approaches the dot and the result depends on near-dot physics.}
  \label{fig:Dx}
\end{figure}

For our die ($L=0.35$~mm) and $Y=\Yval$~eV$^{-1}$, $D_x=80\,\text{\textmu rad}\times[-\ln(1-x)]/(\Area/\text{\textmu m}^2)$. As an example, for 1\% of qubits over a budget of $10^{-4}$ we obtain $D_{1\%}=\DoneMOS\urad$ for \SiMOS{} and \DoneSiGe\urad{} for \SiGe. Figure~\ref{fig:Dx} and Table~\ref{tab:area} give $D_{1\%}$ over the full range of budgets; other fractions follow from the factor $-\ln(1-x)$. The corresponding time $t_x$ at the ground-level dose rate is shown on the right axis of Fig.~\ref{fig:Dx} and compared with simulated strikes in Sec.~\ref{sec:results}.

For $10^{-6}\leq\Inf_*\leq10^{-2}$, the damage-area boundary extends approximately 75--400~nm from the dot in \SiMOS{} and 0.4--1.3\,\textmu m along the lobes in \SiGe{}. These distances exceed the characteristic dimensions of the quantum dots, reducing the sensitivity of the threshold-dose estimate to near-dot processes. This approximation becomes less reliable for larger infidelity thresholds, as indicated by the shaded region in Fig.~\ref{fig:Dx}.

\begin{table*}[t]
\centering
\caption{Damage area $\Area$ and threshold dose $D_{1\%}$ versus the infidelity budget $\Inf_*$ for a 1\,\textmu s idle, computed with the exact gate-stack field, together with the ratio of the far-field power-law area $G_p\rc^2\phi_*^{-2/p}$ to the exact area. $D_x$ for other fractions scales with $-\ln(1-x)$.}
\label{tab:area}
\small
\setlength{\tabcolsep}{4pt}
\begin{ruledtabular}
\begin{tabular}{lcccccc}
 & \multicolumn{3}{c}{\SiMOS} & \multicolumn{3}{c}{\SiGe} \\
\cline{2-4}\cline{5-7}
$\Inf_*$ & $\Area$ (\textmu m$^2$) & $D_{1\%}$ (\textmu rad) & power law/exact & $\Area$ (\textmu m$^2$) & $D_{1\%}$ (\textmu rad) & power law/exact \\ \hline
$10^{-6}$ & 0.512 & 1.57 & 1.02 & 4.23 & 0.19 & 1.01 \\
$10^{-5}$ & 0.233 & 3.47 & 1.04 & 2.37 & 0.34 & 1.01 \\
$10^{-4}$ & 0.103 & 7.8 & 1.09 & 1.32 & 0.61 & 1.02 \\
$10^{-3}$ & 0.044 & 18 & 1.19 & 0.73 & 1.1 & 1.04 \\
$10^{-2}$ & 0.018 & 46 & 1.39 & 0.40 & 2.0 & 1.07 \\
\end{tabular}
\end{ruledtabular}
\end{table*}

The far-field phase of Eq.~\eqref{eq:phi1} yields the damage area in closed form. A single charge exceeds $\phi_*$ within $\sr<\rc(|\gamma(\az)|/\phi_*)^{1/p}$, so that
\begin{equation}
\Area(\Inf_*)\simeq G_p\,\rc^2\,\phi_*^{-2/p},
\label{eq:Apower}
\end{equation}
with $G_3=\pi$ and $G_4=2.396$ (Appendix~\ref{app:arealaw}). Substituting Eq.~\eqref{eq:Apower} and $\phi_*\simeq\sqrt{6\Inf_*}$ into Eq.~\eqref{eq:Dx} gives
\begin{equation}
D_x(\Inf_*)\simeq\frac{-\ln(1-x)\,(6\Inf_*)^{1/p}}{\kappa Y\rho_{\rm Si}L\,G_p\rc^2},
\label{eq:Dxpower}
\end{equation}
where $\rc$ is given by Eq.~\eqref{eq:Rc} and satisfies $\rc^p\propto a\tau$. The asymptotic electrostatic response determines the scaling of the threshold dose. For the modeled \SiMOS{} and \SiGe{} geometries, $D_x\propto\Inf_*^{1/3}$ and $D_x\propto\Inf_*^{1/4}$, respectively. The Stark coefficient and operation time enter through $D_x\propto(a\tau)^{-2/p}$, with $p=3$ for \SiMOS{} and $p=4$ for \SiGe{}. The corresponding trapping-depth dependencies are $D_x\propto z_t^{-2/3}$ and $D_x\propto(z_tz_d)^{-1/2}$, respectively. Using the parameters in Table~\ref{tab:setup} and $\tau=1$\,\textmu s, we obtain
\begin{align}
D_x&\simeq15\,\text{mrad}\times\Inf_*^{1/3}\,[-\ln(1-x)] &&(\text{\SiMOS}),\nonumber\\
D_x&\simeq0.60\,\text{mrad}\times\Inf_*^{1/4}\,[-\ln(1-x)] &&(\text{\SiGe}).
\label{eq:Dxnum}
\end{align}

The accuracy of Eq.~\eqref{eq:Dxpower} depends on the validity of the far-field approximation at the damage-area boundary. The area is overestimated by less than 10\% for $\Inf_*\leq10^{-4}$ in \SiMOS{} and $\Inf_*\leq10^{-2}$ in \SiGe{} (Table~\ref{tab:area}). In \SiMOS{}, the deviation reaches 39\% at $\Inf_*=10^{-2}$ due to the distance dependence of the dielectric enhancement. As the coupling decreases, the boundary approaches the dot and $D_x$ increases slightly faster than $(a\tau)^{-2/p}$. The application to other device geometries is described in Appendix~\ref{app:otherdevices}.

At a time $t$ after calibration, the trapped-charge density is $n=\kappa\dot nt$. The infidelity $\Inf_x(t)$ exceeded by a fraction $x$ of the qubits is determined by
\begin{equation}
\Area\big(\Inf_x(t)\big)=\frac{-\ln(1-x)}{\kappa\dot n\,t}.
\label{eq:Ixdef}
\end{equation}
We solve Eq.~\eqref{eq:Ixdef} numerically with the exact area for all results shown. With the power-law area of Eq.~\eqref{eq:Apower} it has the closed-form solution
\begin{equation}
\Inf_x(t)\simeq\frac16\left[\frac{G_p\rc^2\,\kappa\dot n t}{-\ln(1-x)}\right]^p.
\label{eq:Ixt}
\end{equation}

\section{Results}\label{sec:results}

We evaluate the radiation-induced infidelity distributions for the two reference devices at the terrestrial indoor gamma-ray dose rate. Times are measured relative to the most recent calibration. The time at which a fraction $x$ of the qubits exceeds an infidelity $\Inf_*$ is
\begin{equation}
t_x(\Inf_*)=\frac{-\ln(1-x)}{\kappa\,\dot n\,\Area(\Inf_*)}.
\label{eq:tx}
\end{equation}
Table~\ref{tab:results} summarizes the results for $x=1\%$ and $\tau=1$\,\textmu s. Unless otherwise indicated, the reference calculations assume full charge retention.

\begin{table*}[t]
\centering
\caption{Example results at the ground-level indoor gamma dose rate: time until 1\% of qubits, gates, patches, or dots are affected, for a 1\,\textmu s idle and all charge retained unless stated. The first row gives times from simulated strikes pooled over the five gamma-ray energies. Single-qubit times scale as $1/(\kappa\dot n)$, patch times follow $1/\kappa$ to within a factor of 2; Wilen-type losses correspond to $\kappa=$ \kappaval. Patch entries are for $d=25$ at levels $\Inf_c=10^{-4}$ / $10^{-3}$ / $10^{-2}$.}
\label{tab:results}
\small
\setlength{\tabcolsep}{4pt}
\begin{ruledtabular}
\begin{tabular}{p{.35\linewidth}p{.22\linewidth}p{.22\linewidth}l}
Quantity & \SiMOS & \SiGe & Sec. \\ \hline
Single qubits over $10^{-4}$ & \tqubitMOS & \tqubitSiGe & \ref{sec:singlequbit} \\
Data qubits per charge, $m$, at $10^{-4}$ / $10^{-2}$ & 5 / 0.9 & 66 / 20 & \ref{sec:patches} \\
Patches with an event, Stark idle & \tpatchMOSA{} / \tpatchMOSB{} / \tpatchMOSC & \tpatchSiGeA{} / \tpatchSiGeB{} / \tpatchSiGeC & \ref{sec:patches} \\
\quad with Wilen-type losses & \tpatchMOSlossA{} / \tpatchMOSlossB{} / \tpatchMOSlossC & \tpatchSiGelossA{} / \tpatchSiGelossB{} / \tpatchSiGelossC & \ref{sec:survival} \\
Exchange-to-Stark area ratio $A_J/\Area$, tilted / symmetric (App.~\ref{app:exchange} inputs) & 1.5 / 0.20 & 0.34 / 0.041 & \ref{sec:exchange} \\
Dots changing charge state, $V_m=1$ / 10~mV & \tcsMOS{} / 240~h & \tcsSiGe{} / 290~h & \ref{sec:chargestate} \\
Median shift of 1~mV from the nearest charge & \tpermMOS & \tpermSiGe & \ref{sec:chargestate} \\
Common-mode shift of 1~mV from net charge, $\kappa_{\rm net}=1$ & 21~days & 10~days & \ref{sec:depth} \\
\end{tabular}
\end{ruledtabular}
\end{table*}

\subsection{Single qubits}\label{sec:singlequbit}

For isolated qubits, Eq.~\eqref{eq:tx} with the power-law area of Eq.~\eqref{eq:Apower} gives, at the ground-level dose rate, $Y=\Yval$~eV$^{-1}$, and $\tau=1$\,\textmu s,
\begin{align}
t_x&\simeq\frac{76~\text{days}}{\kappa}\times\Inf_*^{1/3}\,[-\ln(1-x)] &&(\text{\SiMOS}),\nonumber\\
t_x&\simeq\frac{3.0~\text{days}}{\kappa}\times\Inf_*^{1/4}\,[-\ln(1-x)] &&(\text{\SiGe}),
\label{eq:txnum}
\end{align}
which, by Table~\ref{tab:area}, are accurate to within 10\% for budgets up to $10^{-4}$ (\SiMOS) and $10^{-2}$ (\SiGe), and scale with the idle time as $\tau^{-2/p}$. 

\begin{figure*}[t]
  \centering
  \includegraphics[width=\textwidth]{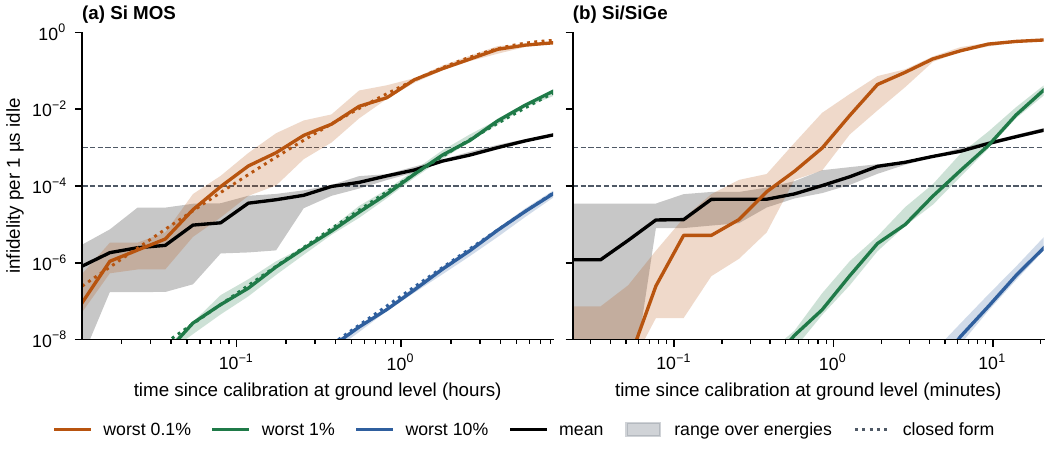}
  \caption{Mean infidelity and infidelity exceeded by 10\%, 1\%, and 0.1\% of qubits during a 1\,\textmu s idle as a function of time since calibration. The simulations assume the ground-level indoor gamma dose rate and full charge retention. Solid curves give the median over five gamma-ray energies from 30~keV to 15~MeV. The bands span the range of the five results. At early times, few charges land near a qubit, increasing the statistical uncertainty in the mean and the upper 0.1\% of the distribution. The dotted curves show the prediction from Eq.~\eqref{eq:Ixdef} using the exact damage area. Its far-field limit is given in closed form by Eq.~\eqref{eq:Ixt}.}
  \label{fig:single}
\end{figure*}

Figure~\ref{fig:single} shows the mean infidelity and the infidelities exceeded by 10\%, 1\%, and 0.1\% of qubits as a function of time since calibration. The mean initially increases linearly with time in both devices, while the upper quantiles increase much more rapidly.

At a constant dose rate, the density of trapped charge increases linearly with time. The characteristic distance from a qubit to the nearest trapped charge therefore decreases as $t^{-1/2}$. In the far field, the vertical electric field in \SiMOS{} falls off as $\sr^{-3}$, whereas the in-plane component along the micromagnet gradient in \SiGe{} falls off as $\sr^{-4}$. For a fixed idle time, the phase shift is proportional to the relevant field component. Since the infidelity is quadratic in the phase shift for small shifts, the upper quantiles grow as $t^3$ and $t^4$, respectively [Eq.~\eqref{eq:Ixt}]. The mean is particularly sensitive to charges trapped close to a dot. In the dilute limit, the fraction of dots with a charge within a given small radius grows linearly with time.

The simulations include the positions and signs of the arriving carriers. For 1\% of the \SiGe{} qubits to exceed an infidelity of $10^{-4}$, the threshold dose in Table~\ref{tab:area} gives 4.4~min at the ground-level dose rate, compared with \tqubitSiGe{} from simulated strikes (Table~\ref{tab:results}). The times obtained from the simulations agree with the predictions of Eq.~\eqref{eq:Ixdef} to within 3\% for \SiMOS{} and 8\% for \SiGe{}. We combine the five gamma-ray energies without spectral weighting (Appendix~\ref{app:verification}).

Our figure of merit is the error of an unrefocused idle, the operation most directly exposed to a static offset. Echoes, dynamical decoupling, or virtual-$Z$ updates remove a known offset from an idle but not from a driven rotation. A $\pi$ gate at Rabi frequency $f_R$ detuned by $\delta f$ has the error of an idle of duration $\tau_\pi=1/\pi f_R$,
\begin{equation}
\Inf_\pi\simeq\tfrac23\big(\delta f/f_R\big)^2.
\label{eq:Ipi}
\end{equation}
Exchange errors (Sec.~\ref{sec:exchange}), charge-state changes (Sec.~\ref{sec:chargestate}), and the abrupt change of the offset at each new strike are not removed by echoes either, so the idle infidelity measures the offset accumulated between recalibrations for the least protected operation.

\subsection{Code patches}\label{sec:patches}

\begin{figure*}[t]
  \centering
  \begin{minipage}[t]{0.48\linewidth}\centering
    \includegraphics[width=\linewidth]{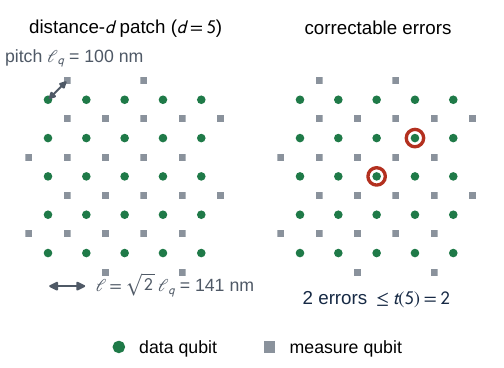}\par\smallskip
    {\small (a)}
  \end{minipage}\hfill
  \begin{minipage}[t]{0.48\linewidth}\centering
    \includegraphics[width=\linewidth]{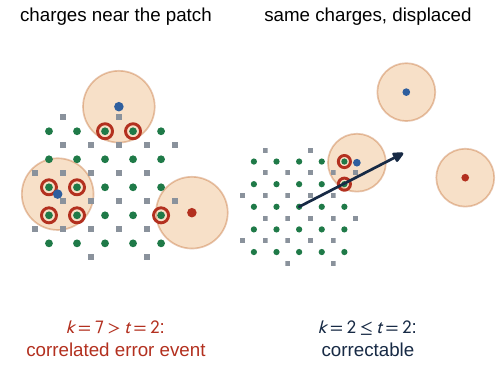}\par\smallskip
    {\small (b)}
  \end{minipage}
  \caption{Code patches. (a) Rotated surface-code patch with $d^2$ data and $d^2-1$ measure qubits; a correlated error event occurs when more than $t(d)=\lfloor(d-1)/2\rfloor$ data qubits exceed a level $\Inf_c$. (b) Damage areas of randomly placed trapped charges at a level of $10^{-4}$, drawn to scale for \SiMOS{} (left), and the same set of charges displaced (right). The label \emph{correctable} indicates that $k\leq t(d)$ data qubits exceed the threshold. This count does not predict the outcome of decoding.}
  \label{fig:patch}
\end{figure*}

The extended electrostatic perturbation of a trapped charge can affect multiple neighboring qubits simultaneously. We consider a rotated surface-code patch of distance $d$~\cite{Fowler2012}, containing $d^2$ data qubits on a square grid with spacing $\ell=\sqrt{2}\ell_q$, where $\ell_q=100$~nm [Fig.~\ref{fig:patch}(a)]. We define a correlated error event as one in which more than $t(d)=\lfloor(d-1)/2\rfloor$ data qubits exceed a prescribed infidelity $\Inf_c$. This criterion quantifies the spatial extent of radiation-induced errors and does not constitute a calculation of the logical error rate.

A single charge raises on average
\begin{equation}
m(\Inf_c)=\frac{\Area(\Inf_c)}{\ell^2}
\label{eq:m}
\end{equation}
data qubits above $\Inf_c$, about 0.9 in \SiMOS{} and 20 in \SiGe{} at $10^{-2}$, and 5 and 66 at $10^{-4}$ (Fig.~\ref{fig:patch}b). Two regimes follow. If $m>t(d)$, one charge typically suffices, and events occur at the rate
\begin{equation}
\Gamma(d)=\kappa\,\dot n\,A_1(d)\simeq\kappa\,\dot n\,(d\ell)^2,
\label{eq:Gamma}
\end{equation}
where $A_1(d)$ is the area in which one charge raises more than $t(d)$ data qubits above $\Inf_c$. Once the damage area is large compared with $\ell^2$, $A_1$ approaches the area of the patch itself, and the rate no longer depends on the level or the Stark coefficient. If $m<t(d)$, an event typically requires several charges within the area $A_\cup(d)$ in which a charge affects at least one data qubit. We estimate the characteristic number of charges required for an event as $j_*=\lfloor t(d)/\max(m,1)\rfloor+1$. The actual number depends on the spatial configuration of trapped charges. For independently landing charges the probability that an event has occurred after a time $t$ is then
\begin{equation}
P(d,t)\simeq1-\sum_{j=0}^{j_*-1}\frac{\mu^j}{j!}\,e^{-\mu},\qquad\mu=\kappa\dot ntA_\cup(d),
\label{eq:Pfail}
\end{equation}
which grows initially as $t^{j_*}$ (Appendix~\ref{app:arealaw}).

\begin{figure*}[t]
  \centering
  \includegraphics[width=\textwidth]{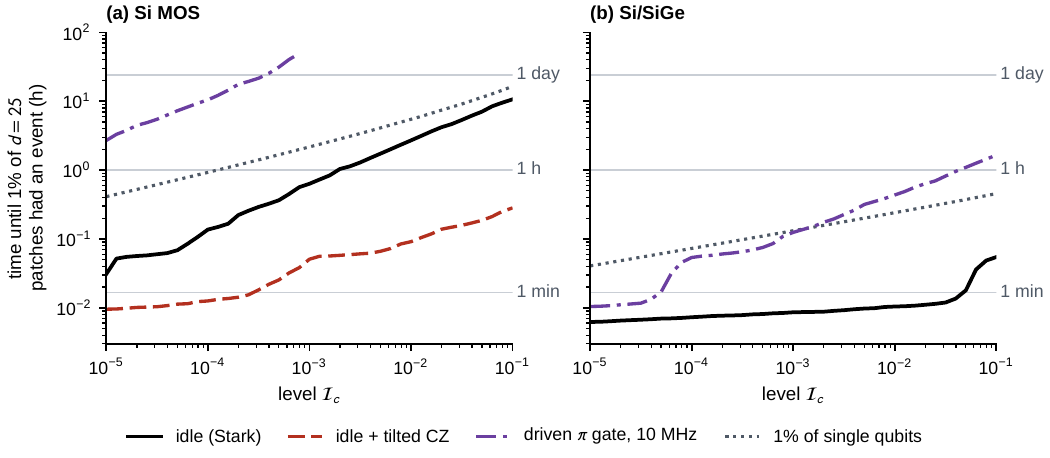}
  \caption{Time until 1\% of $d=25$ patches experience a correlated error event, \textit{i.e.}\ more than $t(d)$ data qubits above the level $\Inf_c$, as a function of $\Inf_c$, from accumulated strikes over five gamma energies at ground level with all charge retained; in the single-charge regime the event rate is $\Gamma\simeq0.01/t$. Solid: Stark error of an unrefocused 1\,\textmu s idle. Dashed (\SiMOS): with strongly tilted CZ gates. Dash-dotted: Stark error of a driven $\pi$ gate at $f_R=10$~MHz, the relevant error when idles are refocused by echoes. Dotted: time until 1\% of isolated qubits reach $\Inf_c$.}
  \label{fig:patchlevel}
\end{figure*}

Figure~\ref{fig:patchlevel} and Table~\ref{tab:results} give the results of accumulated simulated strikes, which evaluate the signed fields of all charges at every data qubit. \SiGe{} is in the single-charge regime for all levels up to a few $10^{-2}$: a $d=25$ patch experiences 23--33 events per day at full retention, close to $\dot n(d\ell)^2=31$ per day and 10--25 times more often than an isolated qubit reaches the same level. For $d=25$, the \SiMOS{} patch is in the multi-charge regime over the idle infidelity thresholds shown in Fig.~\ref{fig:patchlevel}. Because the charges of one strike spread over $\sim$0.3~mm, a \SiMOS{} patch often collects several of them from one strike, which contributes to times about half those of this estimate, whereas in \SiGe{} the grouping into strikes lowers the event rate by a factor of 1.1--1.5 (Appendix~\ref{app:verification}). Event rates scale approximately with $\kappa$.

For a recalibration interval $T_{\rm cal}$, the fraction of time a patch remains affected in the single-charge regime is
\begin{equation}
F_{\rm aff}\simeq\tfrac12\,\Gamma\,T_{\rm cal},
\label{eq:Faff}
\end{equation}
about 1\% for $T_{\rm cal}=1$~min in \SiGe{} at full retention and proportionally more for longer intervals. The minimum practical recalibration interval depends on the intrinsic drift and recalibration overhead of the device.

The operation that sets the error enters only through its damage area. If idles are refocused by echoes (Sec.~\ref{sec:singlequbit}), a driven $\pi$ rotation at Rabi frequency $f_R$ behaves like an idle of duration $1/\pi f_R$ [Eq.~\eqref{eq:Ipi}], which scales the damage area by $(\pi f_R\tau)^{-2/p}$ and can move a patch from the single-charge to the multi-charge regime; exchange errors add the area $A_J$ of Sec.~\ref{sec:exchange} and matter where $A_J$ is comparable with $\Area$ (Fig.~\ref{fig:patchlevel}).

\subsection{Exchange}\label{sec:exchange}

Trapped charge also shifts the detuning and the tunnel barrier of a double dot, and thus the exchange coupling $J$. In a CZ gate, an error $\delta J$ produces the conditional phase error $\phi=\pi\,\delta J/J$, a pure $ZZ$ error with gate infidelity $\Inf_{\rm CZ}=\tfrac45\sin^2(\phi/4)$ (Appendix~\ref{app:exchange}), so that a budget $\Inf_*$ is exceeded when
\begin{equation}
\left|\frac{\delta J}{J}\right|\ge\frac{4}{\pi}\arcsin\sqrt{\frac{5\,\Inf_*}{4}}\simeq\frac{\sqrt{20\,\Inf_*}}{\pi}.
\label{eq:dJthr}
\end{equation}
At $\Inf_*=10^{-4}$, for example, the threshold is \dJthr. Describing the gate by an exchange sensitivity $V_s$, with $\delta J/J=\delta V/V_s$ for a gate-voltage change $\delta V$, and a lever arm $\alpha$, a trapped charge that shifts the relevant potential by $\delta U$ produces the error of Eq.~\eqref{eq:dJthr} when $|\delta U|$ exceeds
\begin{equation}
\delta U_*=\alpha V_s\left|\frac{\delta J}{J}\right|_*.
\label{eq:dUstar}
\end{equation}
The exchange damage area $A_J$ is defined as in Eq.~\eqref{eq:area} with $|\delta U|$ and $\delta U_*$ in place of $|\phi_1|$ and $\phi_*$, and the threshold dose and times follow from Eqs.~\eqref{eq:Dx} and \eqref{eq:tx} with $\Area\to A_J$. For tilted operation the far-field area is $A_J\propto\delta U_*^{-1/2}$, so the exchange threshold dose scales as $(\alpha V_s)^{1/2}\Inf_*^{1/4}$; at the symmetric point, where $\delta U$ is a second difference of the potential, the far-field area falls off as $\delta U_*^{-2/5}$.

The sensitivity of exchange to trapped charge depends on the gate operating point. During tilted operation, the exchange interaction responds to the potential difference between the dots. At the symmetric operating point~\cite{Reed2016,Martins2016}, the first-order detuning sensitivity vanishes, and the response is governed by the barrier potential relative to the dots. The resulting exchange damage area is therefore smaller for symmetric operation. For $\Inf_*=10^{-4}$ and the parameters in Appendix~\ref{app:exchange}, we obtain $A_J/\Area=0.3$--1.5 for tilted operation and $0.04$--0.2 for symmetric operation (Table~\ref{tab:results}). In the far-field limit, the tilted-operation ratio scales as $\Inf_*^{1/12}$ in \SiMOS{} and is independent of $\Inf_*$ in \SiGe{}.

\subsection{Charge survival}\label{sec:survival}

The results above assume that all carriers reaching the device face remain trapped. To estimate how charge losses affect the times in Table~\ref{tab:results}, we use the fraction of pairs escaping prompt recombination and the bulk trapping length inferred by Wilen et al.~\cite{Wilen2021} for a superconducting-qubit chip. The interfaces, metallization, and electric fields differ between devices, so we use these parameters to illustrate the sensitivity to losses. The surviving fraction is $\kappa=$ \kappaval{}, depending on the gamma-ray energy. The single-qubit times increase by factors of 18--29, within 10\% of the $1/\kappa$ dependence in Eq.~\eqref{eq:tx}. For $d=25$ patches the times increase by factors of \lossfactor{}. The patch times can differ from the $1/\kappa$ estimate by a factor of two because losses also change the number of charges that reach a patch in a single strike (Appendix~\ref{app:verification}).

We compare the predicted frequency-jump rates with the 912-day frequency record of \SiGe{} qubits in Ref.~\cite{Record912days}. The device coupling, trapping depth, and radiation environment may differ from those of the reference calculation. The expected number of frequency changes larger than $\delta f_j$ in a total tracking time $t$ is
\begin{equation}
N_j=\kappa\dot nt\,\Area(\delta f_j)\propto\kappa\,Y\dot D\,(a_xz_tz_d)^{1/2}\,\delta f_j^{-1/2}\,t,
\label{eq:Njumps}
\end{equation}
where the proportionality holds in the far field. A record of this kind therefore constrains the combination $\kappa Y\dot D(a_xz_tz_d)^{1/2}$, and Eq.~\eqref{eq:Njumps} applies to any device once its own coupling, depth, and dose rate are inserted. For the reference device at the UNSCEAR dose rate, full retention predicts about 10 jumps above 235~kHz in the $\sim$780 qubit-hours of overnight tracking of Ref.~\cite{Record912days}, where three were observed, and would have moved qubits beyond the observed $\pm$7~MHz band within its stable periods of up to 36 days (Appendix~\ref{app:verification}). The record is thus consistent with $\kappa$ between a few percent, if some of the observed jumps were caused by radiation, and $\sim$0.1--0.3, which includes losses of the Wilen type at its lower end. Charge rearrangements from other sources also contribute to the measured frequency-jump distribution, limiting the inference of radiation-induced charge losses.

We have also assumed that trapped charge accumulates linearly in time. Neutralization by arriving carriers of the opposite sign, whose capture radius the image in the gate reduces to of order 100~nm, and the filling of interface traps limit the trapped density to a few tens per \textmu m$^2$ only after weeks at full retention. These processes primarily affect the long-time potential offset and charge-state stability.

\subsection{Trap depth and net charge}\label{sec:depth}

Where the charge stops is the main open question for \SiGe. In a real heterostructure the strained well sits on a relaxed, graded SiGe buffer several micrometers thick, and carriers from the substrate must cross it. The band offsets at the buffer interfaces and around the well treat electrons and holes differently, and at arrival energies of $\sim$0.1~meV either species may stop at a buried interface or at the misfit-dislocation network of the graded buffer. Under irradiation, substrate electrons appear to stop mainly in the graded buffer~\cite{Lou2026Charge} (Appendix~\ref{app:sensors}), but how this depends on the heterostructure is not known. Charge trapped up to about a micrometer below the well couples more strongly than charge in the well plane, whereas charge more than $\sim$1.2\,\textmu m below the gate no longer produces a single-charge damage area at $10^{-4}$ (Appendix~\ref{app:depth}). Such deep charge acts only through the summed field of many charges, which shifts neighboring qubits nearly together and whose frequency variance
\begin{equation}
\sigma_f^2=\kappa\dot nt\int\big(a_xE_x(\bsr)\big)^2\,\dd^2\sr
\label{eq:sigmaf}
\end{equation}
grows linearly in time (Appendix~\ref{app:arealaw}). For charge at a depth of 2 or 3\,\textmu m it takes 6 or 30~h to push 1\% of \SiGe{} qubits past $10^{-4}$, compared with the analytical estimate of 4.4~min for charge in the well plane. If most charge stops at such depths, the single-charge picture, and with it the single-charge regime for code patches, applies only to the fraction that reaches the well region.

The estimates above assume that the two signs are trapped equally, so that the summed field has zero mean. If electrons and holes are retained with different fractions $\kappa_e$ and $\kappa_h$, a net areal density $n_{\rm net}=\kappa_{\rm net}\dot nt/2$, with $\kappa_{\rm net}=\kappa_e-\kappa_h$, builds up in addition to the fluctuating part. Over distances large compared with the depths it acts as a uniform sheet, which below a gate plane held at fixed potential produces only a vertical field and shifts the dot potential by
\begin{equation}
\delta V_{\rm net}=\frac{e\,n_{\rm net}}{\varepsilon_0}\int_0^{\min(z_t,z_d)}\frac{\dd z}{\varepsilon(z)},
\label{eq:Vnet}
\end{equation}
independent of the trap depth once the charge lies below the dot. Because the in-plane field of a uniform sheet vanishes, and its vertical field vanishes at a dot that lies below it, net charge to first order leaves the frequency of qubits driven through an in-plane gradient (\SiGe) unchanged, does not shift a \SiMOS{} qubit through interface charge, and cancels in the potential differences that set exchange (Sec.~\ref{sec:exchange}). Only net charge below a \SiMOS{} dot would shift its frequency, through the vertical field it produces there. A uniform net charge density produces a common-mode shift of the dot potentials, reducing the charge-state margin $V_m$ and modifying the operating windows of charge sensors and spin readout. At ground level and $\kappa_{\rm net}=1$, Eq.~\eqref{eq:Vnet} gives 0.05~mV per day in \SiMOS{} and 0.10~mV per day in \SiGe{} (dot potential; about ten times more in gate voltage for a lever arm of 0.1~eV/V). Such a common-mode shift is removed by retuning a single global voltage. Under irradiation it has been observed to saturate electrostatically~\cite{Lou2026Charge}.

The depth of the charge also sets how a jump appears at two dots a distance $s$ apart. A charge in the well plane shifts a dot potential appreciably only within a few hundred nanometers, so dots that far apart see different jumps. For charge at a depth $z_t\gg z_d$ the far-field potential $\propto z_tz_d/(\sr^2+z_t^2)^{3/2}$ varies on the scale $z_t$, and the jumps at the two dots agree to within a fraction $\lesssim1.5\,s/z_t$. Equal jumps at neighboring dots and a slow common-mode shift therefore identify charge at depths well beyond $s$, which acts through Eqs.~\eqref{eq:sigmaf} and \eqref{eq:Vnet} rather than as single charges. Applied to charge-sensor measurements on an irradiated \SiGe{} device~\cite{Lou2026Charge}, these relations give a net retention $\kappa_{\rm net}\approx0.3$--0.9 for charge in the buffer and, if the jump rate is representative of the initial trapping, suggest a fraction $\lesssim10^{-2}$ trapped near the well in that device (Appendix~\ref{app:sensors}). If this condition holds, the single-charge Stark times of \SiGe{} qubits lengthen by $\gtrsim10^2$, and the common-mode potential shift of Eq.~\eqref{eq:Vnet} could become the dominant effect of trapped charge.

The \SiMOS{} predictions depend primarily on the effective charge-retention fraction, whereas the \SiGe{} predictions additionally depend on the trapping depth within the heterostructure. For the reference \SiGe{} device, the analytical estimate of 4.4~min assumes trapping in the quantum-well plane. Charge retention near the well of $\lesssim10^{-2}$, or trapping at depths of 2--3\,\textmu m, increases the estimated time to approximately 6~h or longer.

\begin{table*}[t]
\centering
\caption{Main systematic uncertainties of the ground-level times and threshold doses, compared with the statistical uncertainty of $\pm$4--5\% of the strike-based times. Factors $>1$ lengthen the times and raise the tolerable dose.}
\label{tab:systematics}
\small
\setlength{\tabcolsep}{4pt}
\begin{ruledtabular}
\begin{tabular}{p{.19\linewidth}p{.28\linewidth}p{.31\linewidth}l}
Source & Range considered & Effect on times & Sec. \\ \hline
\multicolumn{4}{l}{\emph{Where and how much charge is trapped}} \\
Surviving fraction $\kappa$ & 1 to \kappaval{} (Wilen-type losses) & $\times18$--29 (single qubits), $\times$\lossfactor{} ($d=25$ patches) & \ref{sec:survival} \\
Near-well fraction (\SiGe) & $\lesssim10^{-2}$ (conditional) & $\gtrsim\times100$ (single qubits, conditional) & \ref{app:sensors} \\
Net charge & $\kappa_e\neq\kappa_h$ & mainly a common-mode potential shift & \ref{sec:depth} \\
Trap depth (\SiGe) & interface to 1\,\textmu m below the well & $\times2$ to $\times0.45$ & \ref{app:depth} \\
Deep charge (\SiGe) & 2--3\,\textmu m below the gate & $\times80$--400 (single qubits) & \ref{sec:depth} \\
Device fields & not modeled & via $\kappa$; for patches also clustering & \ref{sec:model} \\
Neutralization, trap filling & capture radius $\sim$100~nm & only beyond weeks & \ref{sec:survival} \\[3pt]
\multicolumn{4}{l}{\emph{Dose and yield}} \\
Muons & 19\% (thin-die estimate) to 37\%~\cite{UNSCEAR2000} of the gamma dose, same $Y$ assumed & $\times0.73$--0.84 & \ref{sec:model} \\
Low-energy photons & assumed 10\% of air kerma at 50--100~keV, $R(E)$ from Ref.~\cite{NISTXray} & $\times0.7$--0.9 & \ref{sec:model} \\
Gamma spectrum & single energies, 30~keV--15~MeV & $\pm$13\% & \ref{app:verification} \\
Yield between energies & $Y=0.228$--0.255 & $\times0.96$--1.07 & \ref{sec:model} \\
Incidence direction & from above and below instead of above only & $\times0.95$ & \ref{sec:model} \\[3pt]
\multicolumn{4}{l}{\emph{Device}} \\
Stark coefficient & $a_z$ over 15--35~MV/m; $a_x$ tenfold & $\times0.8$--1.5 (\SiMOS); $\times0.3$--3 (\SiGe) & \ref{sec:model} \\
Gate layout & gaps, ungated regions & shorter near the array edge & \ref{sec:model} \\
Operation time $\tau$ & 1 to a few \textmu s & $\propto\tau^{-2/p}$ & \ref{sec:benchmarks} \\
Exchange inputs $\alpha V_s$ & tenfold & $\times2.5$--3 (CZ gates) & \ref{sec:exchange} \\
\end{tabular}
\end{ruledtabular}
\end{table*}

\subsection{Low Earth orbit}\label{sec:orbit}

Inside the International Space Station the absorbed dose rate is 0.20--0.36~mGy/day~\cite{Berger2016}, 100--180 times the ground-level gamma rate, carried mostly by protons and heavy ions rather than by gamma rays. If their trapped charge per unit deposited energy is $Y_{\rm orb}$, every time in this section is multiplied by
\begin{equation}
\frac{t^{\rm orbit}}{t^{\rm ground}}=\frac{Y\,\dot D_{\rm ground}}{Y_{\rm orb}\,\dot D_{\rm orbit}}.
\label{eq:orbit}
\end{equation}
For $Y_{\rm orb}=Y$, the estimated times decrease by factors of 100--180. Dedicated transport calculations for protons and heavy ions are required to determine $Y_{\rm orb}$ and the contribution of displacement damage (Appendix~\ref{app:electronics}).

\subsection{Permanent offset and charge-state loss}\label{sec:chargestate}

Trapped charge can continue to accumulate over successive frequency recalibrations. In the median, the nearest charge alone shifts the dot potential by 1~mV within weeks of cool-down (Table~\ref{tab:results}, Appendix~\ref{app:electrostatics}), at or beyond the onset of neutralization and trap filling (Sec.~\ref{sec:survival}), so these are upper estimates of how quickly the offset grows. Its potential eventually moves the dot towards a charge transition, at the rate given by Eq.~\eqref{eq:Pcs}. Each charge that lands near a qubit also produces a sudden frequency jump. A jump rate proportional to the dose rate, together with simultaneous jumps in qubits up to $\sim$0.3~mm apart, would identify radiation as their origin in experiments.

\subsection{Uncertainties}\label{sec:uncertainties}

The principal systematic uncertainties arise from charge retention, trapping depth, Stark sensitivity, and device geometry. These uncertainties are summarized in Table~\ref{tab:systematics} and exceed the statistical uncertainty associated with the simulated radiation events. The reported times should therefore be interpreted as estimates for the specified reference devices and charge-retention conditions.

\section{Conclusion and outlook}\label{sec:conclusion}

We investigated how charge trapped near silicon quantum dots following gamma-ray irradiation affects the operation of spin qubits. Using Geant4 and G4CMP, we calculated the distribution of electrons and holes reaching the surface of a silicon substrate. We then determined how the electric field of the trapped charge shifts the resonance frequency of a qubit in \SiMOS{} and \SiGe{} devices.

To characterize these effects, we defined the threshold dose as a benchmark quantity. It is a reusable benchmark that can be calculated straightforwardly for a given device given a short list of well-defined device inputs: the field sensitivity, gate stack, operation time, trap depth, and retained fraction of trapped charges. For single qubits, we find that the \SiGe{} reference device has a smaller threshold dose than \SiMOS{}, because a single charge produces a larger affected area. 

For both devices, the mean infidelity initially increases linearly with exposure time. In the dilute, far-field regime, the infidelity exceeded by the most strongly affected 1\% of qubits grows approximately as $t^3$ in \SiMOS{} and $t^4$ in \SiGe{}. In other words, the average infidelity hides the effect of the most strongly affected qubits, which are the first to exceed the infidelity budget. The threshold dose is a way of characterizing this property. 

The extent of the perturbation relative to the qubit spacing determines how many neighboring qubits a single trapped charge can affect. For exchange gates, the sensitivity to trapped charge also depends on the operating point and decreases near symmetric operation. However, the same threshold dose framework can be used to characterize multi-qubit effects as well, by replacing the definition of the damage area with a corresponding one, as we demonstrate. Symmetric operation decreases the effective damage area, and correspondingly increases the threshold dose. Similarly, the threshold dose of a code patch can be defined as the dose at which a given fraction of patches contain more affected qubits than the code is guaranteed to correct. Determining the relationship between the threshold dose and code failure requires a full decoder simulation, which we leave to future work.  

The main uncertainties in this analysis are the fraction of charge that is retained and the depth at which it is trapped. In \SiGe{} devices in particular, charges trapped several micrometers below the quantum well raise the threshold dose substantially. Measurements of both quantities for a particular irradiation dose, combined with simulations of carrier transport throughout the substrate, could provide useful device-specific values for the threshold dose.  

\begin{acknowledgments}
We are grateful to I. Drozdov, P. Krogstrup, R. Lutchyn, and M. Svendsen for useful discussions. This work was supported by Nordita and Doublet Labs. AI-assisted tools were used in the preparation of illustrations and formatting of the manuscript. The authors reviewed the resulting material and take full responsibility for its content. 

\end{acknowledgments}

\section*{Code availability}
The analysis code is available at \coderepo.

\appendix

\section{Electrostatics of trapped charge in the gate stack}\label{app:electrostatics}

Because the gate voltages are held fixed, the gates respond to a trapped charge only through the charge induced on their surfaces, and we model them as a single grounded plane at $z=0$. The dot is a point at depth $z_d$, and the charge $q$ lies in the trap plane at depth $z_t$, displaced laterally from the dot by $\bsr$. We write $\sr=|\bsr|$, denote by $\az$ the angle of $\bsr$ from the micromagnet gradient axis and by $\mathbf x$ a point in three dimensions, and define $C_\varepsilon\equiv e/4\pi\varepsilon_0\varepsilon$, the Coulomb constant per elementary charge in a medium of permittivity $\varepsilon$.

\subsection{Uniform dielectric}

If the permittivity $\varepsilon$ is the same everywhere, the potential that vanishes on the plane $z=0$ is that of the charge $q$ at $\mathbf x_q$ together with an image charge $-q$ at the mirror point $\mathbf x_q'$, a height $z_t$ above the gate plane:
\begin{equation}
\Phi(\mathbf x)=C_\varepsilon\frac qe\Big[\frac1{|\mathbf x-\mathbf x_q|}-\frac1{|\mathbf x-\mathbf x_q'|}\Big].
\end{equation}
At the dot, the separations from the charge and from its image are $\mathbf s_{1}=(-\bsr,\,z_t-z_d)$ and $\mathbf s_{2}=(-\bsr,\,-z_d-z_t)$, and the field is $\mathbf E=C_\varepsilon(q/e)[\mathbf s_1/s_1^3-\mathbf s_2/s_2^3]$. Its vertical component and its in-plane component for a charge in the plane of the dot ($z_t=z_d$, as in \SiGe), are
\begin{align}
E_z&=C_\varepsilon\frac qe\Big[\frac{z_t-z_d}{(\sr^2+(z_d-z_t)^2)^{3/2}}+\frac{z_d+z_t}{(\sr^2+(z_d+z_t)^2)^{3/2}}\Big]\nonumber\\
&\xrightarrow{\sr\gg z_d,z_t}\frac qe\,\frac{2C_\varepsilon z_t}{\sr^3},\label{eq:Ez_image}\\
E_x&=-C_\varepsilon\frac qe\,\sr\cos\az\Big[\frac1{\sr^3}-\frac1{(\sr^2+4z_d^2)^{3/2}}\Big]\nonumber\\
&\xrightarrow{\sr\gg z_d}-\frac qe\,\frac{6C_\varepsilon z_d^2\cos\az}{\sr^4}.\label{eq:Ex_image}
\end{align}
In Eq.~\eqref{eq:Ez_image} the charge and its image form a vertical dipole of moment $2qz_t$, whose field falls off as $\sr^{-3}$. In Eq.~\eqref{eq:Ex_image} the image cancels the in-plane field of the charge at leading order, and the remainder follows from the expansion $(\sr^2+4z_d^2)^{-3/2}\simeq\sr^{-3}(1-6z_d^2/\sr^2)$, which gives the dependence $\sr^{-4}\cos\az$.

\subsection{Layered gate stack: \SiMOS}

\begin{figure}[!htb]
  \centering
  \includegraphics[width=\columnwidth]{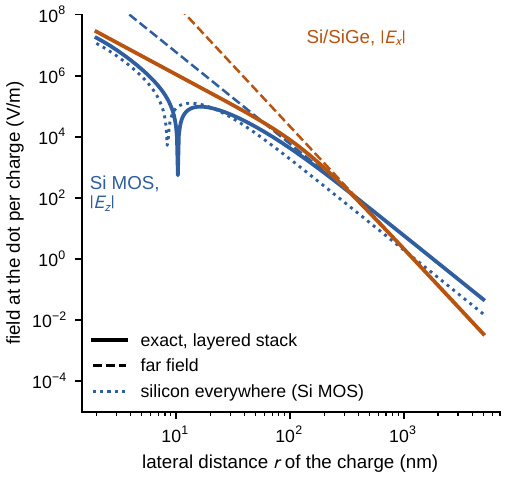}
  \caption{Field at the dot per elementary charge in the gate stack, as a function of the lateral distance of the charge: exact layered result (solid), far-field limit (dashed), and, for \SiMOS, the field for silicon everywhere (dotted).}
  \label{fig:field}
\end{figure}

In the \SiMOS{} device the metal gate occupies $z=0$, the oxide ($\varepsilon_{\rm ox}=3.9$) fills $0>z>-z_t$, and silicon ($\varepsilon_{\rm Si}=11.7$) lies below. The charge sits on the Si/SiO$_2$ interface, and the dot lies a distance $\Delta z=z_d-z_t=1.5$~nm below it in the silicon. We solve Poisson's equation by a Hankel transform in $\sr$. In each layer the transformed potential is a combination $A(k)e^{kz}+B(k)e^{-kz}$, and the coefficients follow from the boundary conditions: the potential vanishes at the metal, is continuous across the interface and decays as $z\to-\infty$, while $\varepsilon\,\partial_z\Phi$ jumps by the surface charge at the interface. The potential and the vertical field at the dot are then
\begin{align}
\Phi(\sr)&=\frac{q}{2\pi\varepsilon_0}\int_0^\infty\!\dd k\,\frac{J_0(k\sr)\,e^{-k\Delta z}}{\varepsilon_{\rm Si}+\varepsilon_{\rm ox}\coth kz_t},\nonumber\\
E_z(\sr)&=-\frac{q}{2\pi\varepsilon_0}\int_0^\infty\!\dd k\,\frac{k\,J_0(k\sr)\,e^{-k\Delta z}}{\varepsilon_{\rm Si}+\varepsilon_{\rm ox}\coth kz_t}.
\label{eq:layered_mos}
\end{align}
For $\varepsilon_{\rm ox}=\varepsilon_{\rm Si}$, the identity $1/(1+\coth kz_t)=\tfrac12(1-e^{-2kz_t})$ reduces Eq.~\eqref{eq:layered_mos} to the image result. For $\sr\gg z_t$ only wavevectors with $kz_t\ll1$ contribute; then $\coth kz_t\simeq1/kz_t$, the denominator approaches $\varepsilon_{\rm ox}/kz_t$, and
\begin{equation}
|E_z|\xrightarrow{\sr\gg z_d,z_t}\frac{|q|}{e}\,\frac{2C_{\rm ox}z_t}{\sr^3},\qquad C_{\rm ox}=\frac{\varepsilon_{\rm Si}}{\varepsilon_{\rm ox}}C_{\rm Si}=3\,C_{\rm Si}.
\end{equation}
This is the image dipole with the permittivity of the oxide: the charge and the charge it induces on the gate form a dipole layer across the oxide. The enhancement over uniform silicon builds up only gradually with distance. The full integral gives 1.4 times the uniform-silicon field at 38~nm, 2.5 times at 130~nm, and the full factor of 3 only beyond $\sim$1\,\textmu m (Fig.~\ref{fig:field}). In the far field the potential is enhanced by the factor $(\varepsilon_{\rm Si}/\varepsilon_{\rm ox})\,[\Delta z+(\varepsilon_{\rm Si}/\varepsilon_{\rm ox})z_t]/(\Delta z+z_t)=8.05$. We evaluate the integrals numerically interval by interval between the zeros of $J_0$, using Gauss--Legendre quadrature up to $k_{\max}=40/\Delta z$.

\subsection{Layered gate stack: \SiGe}

In the \SiGe{} device the metal at $z=0$ is followed by an oxide of permittivity $\varepsilon_{\rm ox}=9$ and thickness $t_{\rm ox}=10$~nm and by SiGe with $\varepsilon_2=13.0$. Charge and dot both lie in the plane of the quantum well at depth $z_d=53$~nm, a distance $w=z_d-t_{\rm ox}$ below the oxide. The oxide and the metal together act on the charge like an image whose strength depends on the wavevector:
\begin{align}
E_{\sr}(\sr)&=C_{\varepsilon_2}\frac qe\Big[\frac1{\sr^2}+\!\int_0^\infty\!\!\dd k\,k\,J_1(k\sr)\,\mathcal Q(k)\,e^{-2kw}\Big],\nonumber\\
\Phi(\sr)&=C_{\varepsilon_2}\frac qe\Big[\frac1{\sr}+\!\int_0^\infty\!\!\dd k\,J_0(k\sr)\,\mathcal Q(k)\,e^{-2kw}\Big],\nonumber\\
\mathcal Q(k)&=\frac{\varepsilon_2-\varepsilon_{\rm ox}\coth kt_{\rm ox}}{\varepsilon_2+\varepsilon_{\rm ox}\coth kt_{\rm ox}}.
\label{eq:layered_sige}
\end{align}
Since the dot lies at $-\bsr$ relative to the charge, $E_x=-E_{\sr}\cos\az$. For $\varepsilon_{\rm ox}=\varepsilon_2$ one finds $\mathcal Q=-e^{-2kt_{\rm ox}}$, a single image at height $z_d$ above the gate, and Eq.~\eqref{eq:layered_sige} reduces to Eq.~\eqref{eq:Ex_image}. The layered field is 0.90 times the uniform-silicon result near the dot and 1.06 times the uniform-silicon result in the far-field limit, due to the dielectric properties of the SiGe and oxide layers.

\subsection{Trap depth in \SiGe}\label{app:depth}

The reference \SiGe{} device places the trapped charge in the plane of the well. For a charge at a different depth $z_t$ in the SiGe, below the oxide, the same layered solution gives the in-plane field at the dot
\begin{align}
E_{\sr}={}&C_{\varepsilon_2}\frac qe\Big[\frac{\sr}{[\sr^2+(z_t-z_d)^2]^{3/2}}\nonumber\\
&+\!\int_0^\infty\!\!\dd k\,k\,J_1(k\sr)\,\mathcal Q(k)\,e^{-k(z_t+z_d-2t_{\rm ox})}\Big],
\label{eq:layered_sige_zt}
\end{align}
which reduces to Eq.~\eqref{eq:layered_sige} for $z_t=z_d$. In the far field the charge and its image act on the dot like a dipole, with $E_x=-(q/e)\,6C'z_tz_d\cos\az/\sr^4$, so that the Stark range grows as $(z_tz_d)^{1/4}$ and the damage area as $(z_tz_d)^{1/2}$. The electrostatic coupling in the far-field regime therefore increases with trapping depth. This far-field growth holds only while the boundary of the damage area lies well beyond $z_t$. For deeper charge the field at the dot no longer reaches the threshold anywhere, and the area falls to zero.

Evaluating Eq.~\eqref{eq:layered_sige_zt} numerically, the damage area at $\Inf_*=10^{-4}$ is 0.66\,\textmu m$^2$ for charge at the oxide interface ($z_t=10$~nm), 1.32\,\textmu m$^2$ in the well plane, 1.76 and 2.36\,\textmu m$^2$ at $z_t=100$ and 200~nm, and reaches a maximum of 2.9\,\textmu m$^2$, 2.2 times the reference value, for $z_t\approx0.4$--0.5\,\textmu m; it falls to 1.2\,\textmu m$^2$ at 1\,\textmu m and vanishes beyond $\sim$1.2\,\textmu m, where the largest in-plane field of the charge at the dot, $\simeq1.7\,C_{\varepsilon_2}(q/e)z_d/z_t^3$ at $\sr\simeq z_t/2$, drops below the threshold. The maximum enhancement depends on the budget: it is 1.6 near $z_t=0.2$\,\textmu m at $10^{-2}$ and 3.2 near 1\,\textmu m at $10^{-6}$. Charge trapped in a graded buffer within about a micrometer of the well, for example at misfit dislocations, would therefore lower the threshold dose by up to a factor of 2--3 relative to the reference case, while charge at the oxide interface raises it by a factor of 2. Where the carriers are trapped in a real heterostructure is not known (Sec.~\ref{sec:depth}).

\subsection{Stark coefficients and the Stark range}\label{app:stark}

In \SiMOS, interface spin--orbit coupling makes the $g$-factor depend on the vertical field, so that $\delta f=a_zE_z$ with $a_z=(\mu_BB/h)\,\partial g/\partial E_z$. Linearizing the measured quadratic Stark shift $\delta f=\eta_2F^2f$~\cite{Veldhorst2014} about the interface field $F$ gives $a_z=2\eta_2Ff$. With $\eta_2=2.2$~nm$^2$/V$^2$, $f=g\mu_BB/h=39.2$~GHz at 1.4~T and $F=26$~MV/m, this is $a_z=4.5$~MHz per MV/m. The coefficient $a_z$ depends on the in-plane direction of $\mathbf B$. To first order in the spin--orbit terms, the $g$-tensor of Ref.~\cite{Tanttu2019} gives $g(\varphi_B)\simeq g_\parallel-(2/\mu_B)\big(\alpha_g^*-\beta_g^*\sin2\varphi_B\big)$, where $\varphi_B$ is the angle of $\mathbf B$ from [100] and $\alpha_g^*$ and $\beta_g^*$ are the Rashba and Dresselhaus contributions, both of which depend on the vertical field. Hence
\begin{equation}
a_z(\varphi_B)=\frac{2B}{h}\left(\frac{\partial\beta_g^*}{\partial E_z}\sin2\varphi_B-\frac{\partial\alpha_g^*}{\partial E_z}\right).
\label{eq:az_angle}
\end{equation}
The Dresselhaus contribution dominates the measured $g$-tensor ($\alpha_g^*/\beta_g^*\approx0.04$--0.09~\cite{Tanttu2019}). Equation~\eqref{eq:az_angle} depends on the ratio of their field derivatives, which has not been measured separately; since both contributions arise from the same confinement against the interface, we assume that they depend similarly on the vertical field, so that this ratio is of the same order. Then $|a_z|$ is largest for $\mathbf B$ along [110] ($\varphi_B=\pm45^\circ$) and nearly vanishes close to [100]. The measurement of Ref.~\cite{Veldhorst2014} was made with the field in plane along [110]~\cite{Veldhorst2015}, so our value of $a_z$ lies close to the maximum over field directions.

Using the Stark coefficients obtained in Sec.~\ref{sec:model}, the Stark ranges follow from Eq.~\eqref{eq:Rc}. For a 1\,\textmu s idle, the far-field expressions give $\rcMOS$~nm for \SiMOS{} and $\rcSiGe$~nm for \SiGe{}. The exact electrostatic kernels give corresponding distances of $\rcMOSnear$~nm and $\rcSiGenear$~nm for a single-charge phase error of 1~rad along the most sensitive direction.

\subsection{Charge-state loss}

Let $V(\sr)$ be the shift of the electrostatic potential at the dot produced by one charge, given by $\Phi$ in Eqs.~\eqref{eq:layered_mos} and \eqref{eq:layered_sige}; the dot level moves by $-eV$. Consider a dot that is tunnel-coupled to a reservoir at rate $\Gamma_t$ and is operated at a margin $V_m$ from the nearest charge transition, where $V_m$ is measured in the electrostatic potential of the dot (a gate-voltage margin multiplied by the lever arm). After a shift $|V|$ it changes its charge at the thermally activated rate $\Gamma_t/[1+e^{e(V_m-|V|)/k_BT}]$. On the time scales of interest this rate acts as a step, and the dot has changed its charge state within a time $t$ if $|V|\gtrsim V_{\rm eff}(t)=V_m-(k_BT/e)\ln(\Gamma_tt)$. Treating the nearest sufficiently strong charge as decisive, in the same way as for the damage area (Appendix~\ref{app:arealaw}), the fraction of dots that have changed state is
\begin{equation}
P_{\rm cs}(t)=1-\exp\!\big[-\kappa\dot n\,t\,A_m\big(V_{\rm eff}(t)\big)\big],
\end{equation}
with $A_m(V)=\int\Theta(|V(\bsr)|-V)\,\dd^2\sr$. We use $T=100$~mK and $\Gamma_t=10^6$~s$^{-1}$ (representative values), for which the thermal term $(k_BT/e)\ln(\Gamma_tt)$ is $\approx0.2$~mV after hours, a significant correction at $V_m=1$~mV that is included in all results. Replacing the step by the full thermally activated probability $1-\exp[-\Gamma_tt\,e^{-e(V_m-V)/k_BT}]$ smears the threshold over $\sim k_BT/e\approx9$\,\textmu V, which changes the area $A_m$ by less than 2\% at $V_m=1$~mV. The many weaker charges outside $A_m$ add a nearly Gaussian potential whose variance, by the argument given for the phase in Appendix~\ref{app:arealaw}, is a fraction of order $\kappa\dot ntA_m$ of $V_{\rm eff}^2$ and is negligible in the dilute regime.

\begin{figure}[!htb]
  \centering
  \includegraphics[width=\columnwidth]{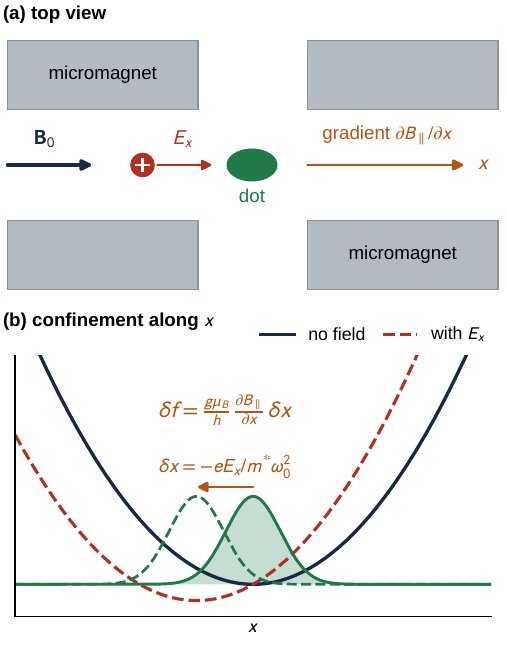}
  \caption{Micromagnet coupling in \SiGe, in top view (a) and along the gradient (b): an in-plane electric field displaces the electron along the gradient of the micromagnet field and thereby changes its Zeeman frequency.}
  \label{fig:micromagnet}
\end{figure}

The calculation assumes that the dot is tuned to the center of its charge-stability region, giving equal margins for both charge signs. Asymmetric tuning can increase the charge-state loss times by up to a factor of two. At margins of several millivolts, the relevant trapped charges lie within approximately one dot diameter, where the point-dot approximation becomes less reliable.

\subsection{Permanent offset}

A time $t$ after cool-down, the nearest charge lies within a distance $\sr$ of a given dot with probability $1-e^{-\pi\sr^2\kappa\dot nt}$, so its median distance is $R_{1/2}=\sqrt{\ln2/(\pi\kappa\dot nt)}$, and the median potential offset it produces is $V(R_{1/2})$. Setting $V(R_{1/2})=1$~mV gives the times quoted in Sec.~\ref{sec:chargestate}.

\section{Damage area, threshold dose, and code patches}\label{app:arealaw}

\subsection{Fidelity of a phase error}

A static phase $\phi$ acts on the qubit as the unitary $U=e^{-i\phi\sigma_z/2}$. For a unitary on a Hilbert space of dimension $d_{\mathcal H}$, the average gate fidelity is $\bar F=(d_{\mathcal H}+|\mathrm{Tr}\,U|^2)/d_{\mathcal H}(d_{\mathcal H}+1)$~\cite{Nielsen2002}. For $d_{\mathcal H}=2$ one has $|\mathrm{Tr}\,U|^2=2(1+\cos\phi)$, so that $\bar F=\tfrac13(2+\cos\phi)$ and $\Inf=\tfrac13(1-\cos\phi)$, which is Eq.~\eqref{eq:infidelity}. Because the fidelity is linear in the channel, averaging over charge configurations gives $\bar F=\tfrac13(2+\mathrm{Re}\langle e^{i\phi}\rangle)$.

\subsection{Damage area in the far field}

\begin{figure*}[t]
  \centering
  \includegraphics[width=0.9\textwidth]{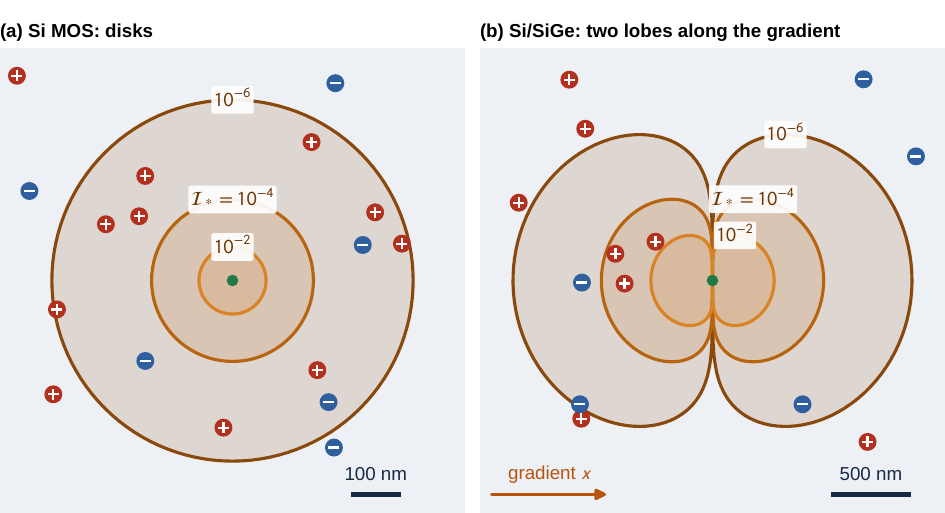}
  \caption{Damage regions, inside which a single charge pushes the qubit over the budget $\Inf_*$, for $\Inf_*=10^{-2}$, $10^{-4}$, and $10^{-6}$ (1\,\textmu s idle), drawn to scale together with randomly placed charges of both signs. The regions are disks in \SiMOS{} and pairs of lobes along the micromagnet gradient in \SiGe.}
  \label{fig:nearzones}
\end{figure*}

In the far-field form of Eq.~\eqref{eq:phi1}, a single charge exceeds the threshold phase $\phi_*$ for $\sr<R(\az)=\rc(|\gamma(\az)|/\phi_*)^{1/p}$. Integrating over the azimuth gives
\begin{equation}
\Area(\Inf_*)=\frac12\int_0^{2\pi}\!R(\az)^2\dd\az=G_p\,\rc^2\,\phi_*^{-2/p},
\end{equation}
with
\begin{equation}
G_p=\frac12\int_0^{2\pi}\!|\gamma(\az)|^{2/p}\dd\az .
\end{equation}
For \SiMOS{} ($\gamma=1$, $p=3$) this is $G_3=\pi$, and for \SiGe{} ($\gamma=\cos\az$, $p=4$) it is $G_4=\sqrt\pi\,\Gamma(3/4)/\Gamma(5/4)=2.396$. Along the most sensitive direction a charge exceeds the budget out to $R_{\max}=\rc\phi_*^{-1/p}$, which is the radius $R_0$ of the disk in \SiMOS{} and the length of the lobes in \SiGe. The damage regions are therefore disks in \SiMOS{} and pairs of lobes $\sr<R_{\max}|\cos\az|^{1/4}$ in \SiGe{} (Fig.~\ref{fig:nearzones}).

\subsection{Fraction of qubits over budget}

The number of charges within the damage area of a qubit is Poisson distributed with mean $n\Area$, so that $P=1-e^{-n\Area}$. This neglects qubits pushed over budget by the combined phase of many distant charges, as well as near charges partly canceled by a neighbor of opposite sign. The distant charges add a nearly Gaussian phase of variance
\begin{equation}
\mathrm{Var}_{\rm far}=n\!\int_{\sr>R(\az)}\!\!\phi_1^2\,\dd^2\sr=\frac{n\Area\,\phi_*^2}{p-1},
\end{equation}
where we have used $R(\az)^{2-2p}=R(\az)^2\phi_*^2/(\rc^{2p}\gamma^2)$. Both corrections are therefore of relative order $n\Area/(p-1)$. The accumulated strikes of Sec.~\ref{sec:results}, which contain charges of both signs, follow $P=1-e^{-n\Area}$ within their sampling noise (Appendix~\ref{app:verification}).

\subsection{Code patches}

The data qubits of a rotated distance-$d$ patch sit on a square grid of spacing $\ell=\sqrt2\,\ell_q$, where $\ell_q=100$~nm is the qubit pitch, so that $\ell^2=0.02$\,\textmu m$^2$. A time $t$ after calibration, the number of data qubits above a level $\Inf_*$ is
\begin{equation}
k_d(t)=\sum_{i\in{\rm data}}\mathbf 1\Big[\Big|\sum_js_j\phi_1(\bsr_i-\bsr_j)\Big|\ge\phi_*\Big],
\end{equation}
where the inner sum runs over all trapped charges $j$ with signs $s_j$, and a correlated error event has occurred when $k_d>t(d)=\lfloor(d-1)/2\rfloor$, with $\phi_*$ set by the level $\Inf_c$ of Sec.~\ref{sec:patches}. If charges land independently, one charge raises an average of $m=\Area/\ell^2$ data qubits above the infidelity threshold, about $j_*=\lfloor t(d)/\max(m,1)\rfloor+1$ charges are needed for an event, and
\begin{equation}
P_{\rm ev}(d,t)\simeq\Pr\big[\mathrm{Poisson}\big(\kappa\dot nt\,A_\cup(d)\big)\ge j_*\big],
\end{equation}
where $A_\cup(d)$ is the area within which a charge raises at least one data qubit above the infidelity threshold. When $m>t(d)$, a single charge typically suffices and $P_{\rm ev}=1-e^{-\kappa\dot nt A_1(d)}$, with $A_1(d)$ the area within which one charge raises more than $t(d)$ data qubits above the infidelity threshold. The patch results of Sec.~\ref{sec:results} are obtained from accumulated reconstructed strikes, which evaluate $k_d(t)$ directly with signed charges; the independent-charge expression serves as the cross-check of Appendix~\ref{app:verification}.

\subsection{Other codes and qubit layouts}\label{app:othercodes}

For an arbitrary qubit layout with data-qubit positions $\bsr_i$, a trapped charge at $\bsr$ affects the set
\begin{equation}
\mathcal{S}(\bsr)=
\left\{i:\left|\phi_1(\bsr_i-\bsr)\right|\geq\phi_*\right\}.
\end{equation}
The mean number of affected data qubits is $m=\varrho_d\Area(\Inf_*)$, where $\varrho_d$ is the areal data-qubit density. Within this model, the spatial distribution of errors follows from the physical positions of the qubits.

For codes with different $X$ and $Z$ distances, the coherent phase errors considered here motivate using the $Z$ distance in the reference event criterion. Quantitative logical error rates require incorporating the correlated phase errors and their temporal persistence into a decoder simulation.

\subsection{Threshold dose of other devices}\label{app:otherdevices}

For alternative device geometries, the single-charge electrostatic response is used to evaluate $\Area(\Inf_*)$ through Eq.~\eqref{eq:area}. The corresponding threshold dose follows from Eq.~\eqref{eq:Dx}, using the appropriate carrier yield, charge-retention fraction, and substrate dimensions. Where the damage-area boundary lies in the far-field regime, the asymptotic expressions of Eq.~\eqref{eq:Dxpower} may be used.

\subsection{Application to charge-sensor data}\label{app:sensors}

Charge sensors respond to the dot potential, so the procedure applies with the potential threshold $V_j$ of a detectable jump in place of $\phi_*$: single charges produce jumps at a rate $\kappa\dot n\,A_m(V_j)$, and accumulated net charge shifts all dots by Eq.~\eqref{eq:Vnet}. We apply the electrostatic model to the measurements of Lou et al.~\cite{Lou2026Charge}, who irradiated a \SiGe{} device with a $^{137}$Cs source and tracked two charge sensors 0.42\,\textmu m apart. The source strength and geometry give $\approx$21\,\textmu Gy/h in silicon neglecting attenuation in the cryostat and the escape of recoil electrons, and $\approx$12\,\textmu Gy/h from the energy deposits in their Geant4 model, 150--250 times our ground-level rate. The depth of their well is $\approx$69~nm below the gate, including the dielectric. The lever arm is 0.12~eV/V. The jump threshold of 0.16~mV in gate voltage corresponds to 19\,\textmu V in dot potential.

Our yield, scaled to their die thickness and dose rate, sends 9--28 electrons per \textmu m$^2$ per hour to the buffer interface (the lower value for the smaller fraction of carriers that reaches the device face of a thicker die), against 15 from their own estimate. The initial slope of their common-mode shift, 6.6~mV/h in gate voltage, corresponds by Eq.~\eqref{eq:Vnet} to 8 net electrons per \textmu m$^2$ per hour, so $\kappa_{\rm net}\approx0.3$--0.9. Their saturated shift of 33~mV corresponds to $\approx$40 net electrons per \textmu m$^2$, consistent with their estimate of the charge trapped in the buffer. A single electron in the buffer, 1.2--4\,\textmu m below the well, shifts a dot by only 1--11\,\textmu V, so the observed jumps, nearly equal at both sensors, are the summed charge of many carriers. A single charge in the well plane exceeds the threshold within 0.37\,\textmu m of a sensor, an area of 0.42\,\textmu m$^2$, and only 6\% of such jumps would agree to within 30\% at the two sensors. With the source on and the shift saturated, jumps above threshold occurred at 0.05~h$^{-1}$ (95\% upper limit 0.1~h$^{-1}$), against $\sim$13~h$^{-1}$ expected if all arriving carriers of both signs were trapped in the well plane. If this rate represented the initial trapping probability, the fraction trapped near the well would be $\lesssim 10^{-2}$. However, accumulated charge may alter the arrival and trapping of later carriers, and the second sensor was too noisy for jump analysis in this case. The estimated upper bound therefore depends on how closely the saturated rate approximates the initial rate. Screening by accumulated regions near the sensors, which shrinks $A_m$, would weaken this limit by the same factor. These are order-of-magnitude estimates, limited mainly by electron flux and the small number of jumps.

\section{Exchange}\label{app:exchange}

\subsection{Gate error from an exchange error}

A CZ gate accumulates the conditional phase $2\pi Jt=\pi$. In the regime of large Zeeman-energy difference the exchange interaction acts on the computational states as $(J/4)(Z_1Z_2-1)$, and the single-qubit $Z$ rotations that complete the CZ gate are calibrated for the nominal $J$, so that an error $\delta J$ produces the error unitary $U_{\rm err}=\exp(-i\phi Z_1Z_2/4)$ up to a global phase, with conditional phase error $\phi=\pi\,\delta J/J$. This is a pure $ZZ$ error: it shifts the phases of $|01\rangle$ and $|10\rangle$ relative to $|00\rangle$ and $|11\rangle$ and leaves the single-qubit frames unchanged. With $d_{\mathcal H}=4$ and $|\mathrm{Tr}\,U_{\rm err}|^2=16\cos^2(\phi/4)$, the average gate fidelity of Appendix~\ref{app:arealaw} gives
\begin{equation}
\Inf_{\rm CZ}=\tfrac45\sin^2(\phi/4)\simeq\frac{\phi^2}{20}.
\end{equation}
Writing the error instead as ${\rm diag}(1,1,1,e^{i\phi})$ would add uncalibrated single-qubit $Z$ rotations by $\phi/2$ and overstate the infidelity by a factor of 3.
A budget $\Inf_*$ is therefore exceeded when
\begin{equation}
\left|\frac{\delta J}{J}\right|\ge\frac4\pi\arcsin\sqrt{\frac{5\,\Inf_*}{4}}\simeq\frac{\sqrt{20\,\Inf_*}}{\pi},
\end{equation}
which is, for example, \dJthr{} at $\Inf_*=10^{-4}$.

\subsection{Exchange error from trapped charge}

We describe the gate by an exchange sensitivity $V_s$, defined by $\delta J/J=\delta V/V_s$ for a change $\delta V$ of the gate voltage, and by a lever arm $\alpha$ that converts gate voltage into dot potential. A trapped charge that shifts the relevant potential by $\delta U$ acts like a gate-voltage change $\delta V=\delta U/\alpha$, so that the threshold is
\begin{equation}
\delta U_*=\alpha V_s\left|\frac{\delta J}{J}\right|_*.
\end{equation}
The exchange damage area is $A_J=\int\Theta(|\delta U(\bsr)|-\delta U_*)\,\dd^2\sr$, with $\delta U$ obtained from the potential kernels of Appendix~\ref{app:electrostatics}. In tilted operation $\delta U$ is the difference between the potentials at the two dots; at the symmetric point it is the potential at the barrier, midway between the dots, minus the mean of the potentials at the two dots. The dots are 60~nm (\SiMOS) and 100~nm (\SiGe) apart. We use representative values of $V_s$ and $\alpha$.

\begin{table*}[t]
\centering
\caption{Exchange: single-charge damage area for a CZ error of $10^{-4}$ and its ratio to the Stark damage area.}
\label{tab:exchange}
\small
\setlength{\tabcolsep}{4pt}
\begin{ruledtabular}
\begin{tabular}{lcc}
Device, operation & Area (\textmu m$^2$) & Ratio to Stark area \\ \hline
\SiMOS, symmetric & 0.021 & 0.20 \\
\SiMOS, tilted & 0.15 & 1.5 \\
\SiGe, symmetric & 0.054 & 0.041 \\
\SiGe, tilted & 0.45 & 0.34 \\
\end{tabular}
\end{ruledtabular}
\end{table*}

\subsection{Symmetric operation}

At the symmetric point~\cite{Reed2016,Martins2016} the exchange is pulsed with the barrier gate and depends on it exponentially, so that $V_s$ is the voltage for an $e$-fold change of $J$. In a \SiGe{} device, $J\propto\exp(v_B/V_s)$ with $1/V_s=24.2$~V$^{-1}$ for the virtual barrier voltage $v_B$~\cite{Xue2022}, \textit{i.e.}\ $V_s\approx41$~mV. In a \SiMOS{} array, exchange control rates of 5--60 decades per volt have been estimated from measured tunnel couplings~\cite{Lim2025}, corresponding to $V_s=1/(\ln10\times\text{rate})\approx7$--90~mV. We take $V_s=30$~mV for both platforms.

\subsection{Tilted operation}

Away from the symmetric point, the Hubbard model of a double dot gives $J\simeq4t_c^2U/(U^2-\varepsilon^2)$ for tunnel coupling $t_c$, charging energy $U$, and detuning $\varepsilon$, so that
\begin{equation}
\frac{\delta J}{J}=\frac{2\varepsilon\,\delta\varepsilon}{U^2-\varepsilon^2}\equiv\frac{\delta\varepsilon}{\varepsilon_s},\qquad \varepsilon_s=\frac{U^2-\varepsilon^2}{2\varepsilon}.
\end{equation}
For a charging energy of a few meV, $\varepsilon_s\sim U$ at moderate tilt and $\varepsilon_s\sim0.1U$ at $\varepsilon\approx0.9U$. We take $V_s=3$--5~mV, which with $\alpha=0.1$~eV/V corresponds to $\varepsilon_s=0.3$--0.5~meV, \textit{i.e.}\ to the strongly tilted end, as a conservative bracket. The resulting six- to tenfold ratio of $V_s$ between symmetric and tilted operation is of the same order as the reduction in charge-noise sensitivity reported for symmetric operation~\cite{Reed2016,Martins2016}.

\subsection{Lever arm and resulting areas}

We take $\alpha=0.1$~eV/V, typical of plunger gates in both platforms, for both the dot and the barrier potential. A shift common to barrier and dots leaves $J$ unchanged, so that at the symmetric point only the shift of the barrier relative to the dots matters. Since a distant charge shifts all three almost equally, symmetric operation is much less sensitive than tilted operation. With these inputs, $\delta U_*=43$\,\textmu eV (symmetric) and 5.7\,\textmu eV (tilted) at $\Inf_*=10^{-4}$, and Table~\ref{tab:exchange} lists the resulting areas. Because $A_J$ depends on $\delta U_*\propto\alpha V_s$ through a power law of the potential kernel, a tenfold change of $\alpha V_s$ changes $A_J$ by a factor of 2.5--3 (in the far field $A_J\propto(\alpha V_s)^{-1/2}$ for tilted and $(\alpha V_s)^{-2/5}$ for symmetric operation). The estimated damage areas for symmetric operation depend on the assumed barrier response and may increase when second-order detuning contributions are included.

\section{Model validation}\label{app:verification}

\subsection{Simulation details}\label{app:simdetails}

The simulations use Geant4~11.4.1~\cite{Geant4_2003,Geant4_2016} with the \texttt{G4EmStandardPhysics\_option4} list (Livermore photoabsorption, the Monash Compton model with atomic binding, Penelope ionization below 100~keV, and fluorescence and Auger emission) and a 1\,\textmu m production cut (about 1~keV in silicon), and G4CMP V10-05-00~\cite{G4CMP2023} with a mean energy of 3.81~eV per pair and a Fano factor of 0.15. The die has a $\langle100\rangle$ surface normal, with the crystal axes rotated by 45$^\circ$ about the normal relative to the die edges. Each run fires a pencil beam perpendicular to the top face at its center, starting 0.2\,\textmu m above it; between $3.4\times10^4$ and $1.4\times10^6$ gammas were fired per energy, of which 1{,}685--5{,}066 interacted. To save computing time G4CMP follows one carrier in 20, with weight 20 (Appendix~\ref{app:reconstruction}). Times are measured from the gamma's first interaction. Phonons are simulated but not used here. At 662~keV, moving the beam 3~mm off center, tilting it by 45$^\circ$, or sending it in through the bottom face changes the fraction of carriers that reach the top face from 0.463 to 0.455, 0.467, and 0.512; the last reflects the forward motion of the fast electrons. Averaging incidence from above and below gives a $Y$ about 5\% higher than normal incidence from above. We use this as an estimate for an isotropic field.

\subsection{Full model}

\begin{figure*}[t]
  \centering
  \includegraphics[width=\textwidth]{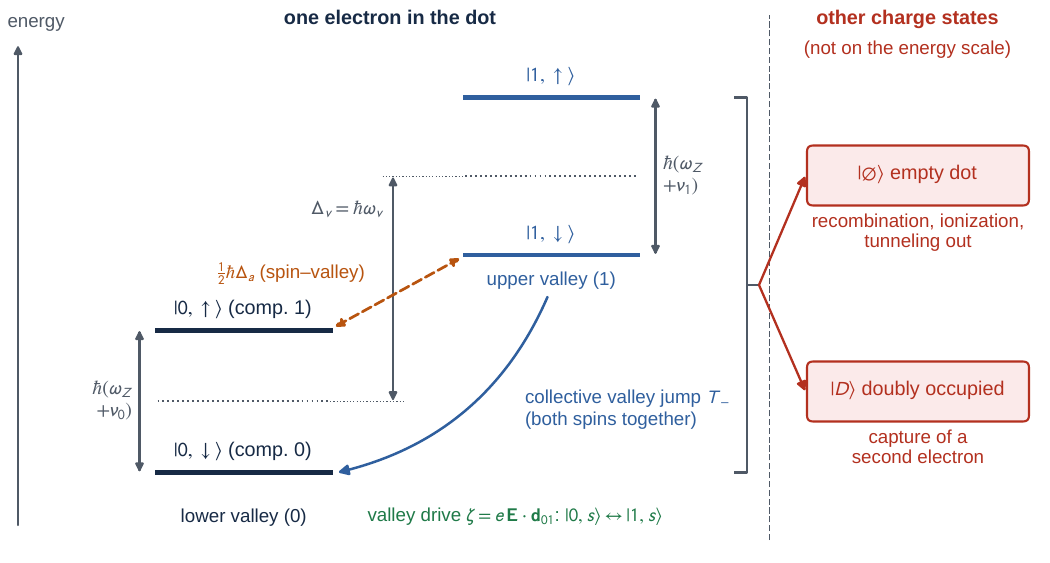}
  \caption{States of one dot. Left: one-electron spin--valley levels on a schematic energy axis. The qubit is the lower-valley doublet (computational states 0 and 1); $\nu_{0,1}$ are the Stark shifts of the two doublets, $\Delta_v$ the valley splitting, $\Delta_a$ the spin--valley coupling, and $\zeta$ the field-driven valley coupling. Right: the empty and the doubly occupied dot, which are reached by changes of the electron number and are drawn separately because they have no defined energy on this scale.}
  \label{fig:levels}
\end{figure*}

The full model describes one electron in a dot with two valley states $v\in\{0,1\}$ and spin $s=\pm$, plus two absorbing states for an empty and a doubly occupied dot (Fig.~\ref{fig:levels}). Spin is conserved by the coherent and jump terms considered here, so in the valley basis $\{|0,s\rangle,|1,s\rangle\}$ the one-electron Hamiltonian is block diagonal,
\begin{equation}
\frac{H_s}{\hbar}=\begin{pmatrix}\tfrac s2\big(\omega_Z+\nu_0\big) & \zeta/\hbar\\ \zeta^*/\hbar & \omega_v+\tfrac s2\big(\omega_Z'+\nu_1\big)\end{pmatrix},
\end{equation}
with Stark shifts $\nu_v(t)=2\pi\,\mathbf a_v\!\cdot\!\mathbf E(t)$, valley drive $\zeta(t)=\langle0,s|H|1,s\rangle=e\,\mathbf E(t)\!\cdot\!\mathbf d_{01}$ with valley dipole matrix element $\mathbf d_{01}=\langle0|\mathbf r|1\rangle$ and $d_{10}=|\mathbf d_{01}|$, valley splitting $\Delta_v=\hbar\omega_v$, and upper-valley Zeeman frequency $\omega_Z'=\omega_Z+\delta\omega_Z$. The field $\mathbf E(t)=\sum_jq_j\mathbf K(\mathbf x_d-\mathbf x_j(t))$ sums the image-plane kernel $\mathbf K$ over all carriers: stopped ones, and moving ones, which we approximate by straight lines from their creation point to their first arrival at the device face and on to their end point. The straight lines replace the scattered paths of the transport simulation and affect only the transient field. The solver contains no spin-flip terms, which permits the block form; the spin--valley coupling $\Delta_a$ of Fig.~\ref{fig:levels} enters only through the valley hotspot, which we neglect for the reason given below.

The density matrix evolves according to
\begin{equation}
\dot\rho=-\tfrac i\hbar[H,\rho]+\textstyle\sum_\pm\Gamma_\pm\mathcal D[T_\pm]\rho-\tfrac12\{W,\rho\},
\end{equation}
where $\mathcal D[O]\rho=O\rho O^\dagger-\tfrac12\{O^\dagger O,\rho\}$. The second term gives collective valley jumps up and down at rates $\Gamma_\pm$, with $T_+=\sum_s|1,s\rangle\langle0,s|$, which preserve the spin coherence between valleys. The last term contains the loss-rate operators $W=\sum_kW_k$ for capture, recombination, and impact ionization, and the probability of each first loss is recorded as $\dot P_k=\mathrm{Tr}\,[W_k\rho]$. Capture, recombination, and impact ionization are evaluated for carriers arriving within an encounter radius of 10~nm (\SiMOS) or 28~nm (\SiGe) of the dot.

Capture requires an arriving electron to enter the dot and relax irreversibly into the bound two-electron state. We describe this by a single two-electron resonance of Breit--Wigner form~\cite{StoneLee1985},
\begin{equation}
p_c(E)=\frac{\hbar^2\Gamma_t\Gamma_r}{(E-E_r)^2+\hbar^2(\Gamma_t+\Gamma_r)^2/4},
\end{equation}
with $E$ the kinetic energy of the arriving electron, $E_r$ the resonance energy, $\Gamma_t$ the tunnel rate between the dot and its surroundings, and $\Gamma_r$ the inelastic relaxation rate into the bound state. For $\Gamma_t=3\times10^7$~s$^{-1}$, at or above measured dot--reservoir tunnel rates~\cite{Thalakulam2011}, and $1/\Gamma_r=140$~ps, the calculated phonon relaxation time of a 1~meV orbital excitation in a silicon dot~\cite{TahanJoynt2014}, averaging $p_c$ over arrival energies, since $E_r$ is not known for a given dot, gives $3\times10^{-6}$--$1.2\times10^{-4}$, depending on the arrival spectrum and on $\Gamma_t$. We adopt $P_c=10^{-4}$, near the upper end of this range, and assign the same value $P_h=10^{-4}$ to the recombination of an arriving hole with the dot electron, for which we have no separate estimate. An electron that reaches the device face directly inside the footprint of the dot needs no tunneling: it arrives within the confining potential and can relax on the 140~ps scale, so for such arrivals $P_c$ may approach unity, and we regard $P_c$ as uncertain between $10^{-4}$ and 1. The conclusions of this appendix hold over this range, because almost every carrier within the encounter radius lies deep inside the Stark damage area, where the qubit is over budget whether or not the carrier is captured. Only the comparison of encounters with the potential channel of charge-state loss depends on $P_c$: with $P_c=1$ for electrons, encounters change the charge state of a dot at 0.4 (\SiMOS) and 4 (\SiGe) times the rate of the potential channel at a 10~mV margin, and at 0.02 and 0.08 times that rate at 1~mV.

Impact ionization requires the arriving carrier to transfer at least the binding energy of the dot electron, $I_b\approx8$~meV, which gives a strict upper bound: only 0.3--3\% of the electrons and 0.1--1.5\% of the holes arrive above $I_b$, mainly carriers created close to the device face that have not fully relaxed, so $P_I$ is at most a few percent. For an estimate we use the classical binary-encounter (Thomson) cross section with the screened Coulomb interaction of silicon,
\begin{equation}
\sigma_I(E)=\pi\Big(\frac{e^2}{4\pi\varepsilon_0\varepsilon_{\rm Si}}\Big)^2\Big(\frac1{I_b}-\frac1E\Big)\frac1E\qquad(E>I_b),
\end{equation}
which peaks at 186~nm$^2$ at $E=2I_b$. Averaged over the simulated arrival energies and divided by the encounter area $\pi r_{\rm enc}^2$, it gives $P_I=(0.9$--$8)\times10^{-3}$ for electrons and $(0.3$--$4)\times10^{-3}$ for holes in \SiMOS, and $(1$--$10)\times10^{-4}$ and $(0.4$--$6)\times10^{-4}$ in \SiGe, where the larger encounter radius dilutes the same cross section; we use values near the upper ends. The binding energy is the main device-specific unknown: since $\sigma_I\propto1/I_b^2$ near its peak and more carriers exceed a lower threshold, a binding energy of a few meV would raise these values by up to an order of magnitude, and the classical treatment near threshold and the screening by the gate add perhaps a factor of 2--3.

For a carrier of weight $w$, the surviving probability is $(1-P)^w$. The fidelity is the average gate fidelity of the surviving channel, restricted to the lower-valley qubit, with respect to the ideal idle, and any lost probability counts as failure.

\begin{figure*}[t]
  \centering
  \begin{minipage}[t]{0.48\linewidth}\centering
    \includegraphics[width=\linewidth]{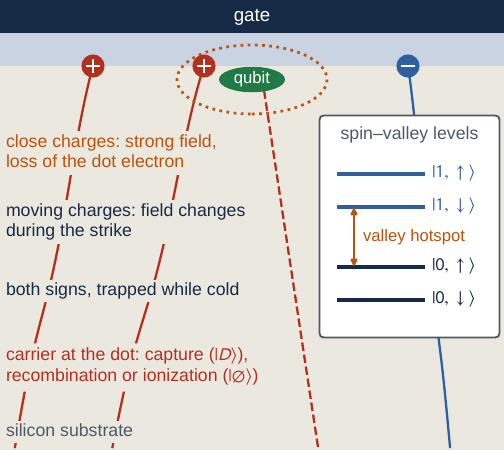}\par\smallskip
    {\small (a)}
  \end{minipage}\hfill
  \begin{minipage}[t]{0.48\linewidth}\centering
    \includegraphics[width=\linewidth]{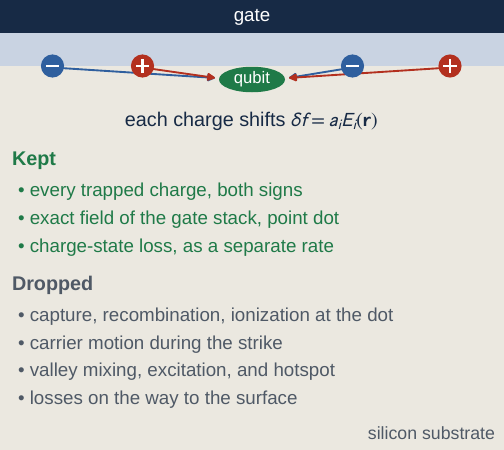}\par\smallskip
    {\small (b)}
  \end{minipage}
  \caption{(a) Processes included in the full model. (b) Processes retained in the reduced model of Sec.~\ref{sec:model}. The states of the full model are those of Fig.~\ref{fig:levels}.}
  \label{fig:fullmodel}
\end{figure*}

\subsection{Reduced model and valley mixing}

The reduced model retains $H_s$ with static fields only. Its lower eigenvalue for each spin is
\begin{equation}
\mathcal E_s=\frac{s\hbar}2\big(\omega_Z+\nu_0\big)+\frac{\Delta_s-\sqrt{\Delta_s^2+4|\zeta|^2}}2,
\end{equation}
with
\begin{equation}
\Delta_s=\Delta_v+\tfrac{s\hbar}2\big(\delta\omega_Z+\nu_1-\nu_0\big),
\end{equation}
and the qubit frequency is $(\mathcal E_+-\mathcal E_-)/\hbar$. To second order in $\zeta$, valley mixing adds $|\zeta|^2(1/\Delta_--1/\Delta_+)/\hbar\propto E^2$ to the linear Stark shift and reduces the lower-valley weight by $|\zeta|^2/\Delta_s^2$. Both terms grow faster with the field than the Stark shift, so mixing matters mainly close to the dot. It changes $D_x$ by at most 4\% for $d_{10}=1$~nm: where a charge crosses the budget, the valley term is a correction of up to $\sim$25\% whose sign depends on the sign of the charge, so it largely cancels between the two signs. For \SiGe{} the change is below 1\%.

\subsection{Processes neglected by the reduced model}

\begin{table*}[t]
\centering
\caption{Charge-mediated processes beyond the Stark shift, included in the full model of Appendix~\ref{app:verification}.}
\label{tab:neardot}
\small
\setlength{\tabcolsep}{4pt}
\begin{ruledtabular}
\begin{tabular}{p{.15\linewidth}p{.28\linewidth}p{.19\linewidth}p{.28\linewidth}}
Process & Mechanism & Where it acts & Effect on the results \\ \hline
Valley mixing & field couples the valleys through $d_{10}$; shift quadratic in the field & where a charge crosses the budget & correction $\lesssim$25\%, sign follows the charge and largely cancels; $D_x$ changes $\le$4\% \\
Valley excitation & field change within $h/\Delta_v$ leaves the electron in the upper valley & carriers passing close to the dot & near-dot infidelities change, all stay above $7.5\times10^{-4}$; distant events unaffected \\
Valley hotspot & valley splitting equal to the Zeeman energy; fast spin relaxation & charge within $\sim$10~nm (\SiMOS), $\sim$120~nm (\SiGe) & inside the radius where the Stark shift randomizes the qubit; background relaxation belongs to the device's own budget \\
Carrier encounters & capture, recombination, impact ionization & arrival within 10~nm (\SiMOS), 28~nm (\SiGe) & area at most 2\% (\SiMOS) and 0.6\% (\SiGe) of the damage area for budgets up to $10^{-2}$ \\
Carriers in flight & transient fields before carriers stop & gates within $\sim$100~ns of a strike & negligible fraction of the time (99\% arrive within 0.8\,\textmu s) \\
\end{tabular}
\end{ruledtabular}
\end{table*}

\begin{figure}[!htb]
  \centering
  \includegraphics[width=\columnwidth]{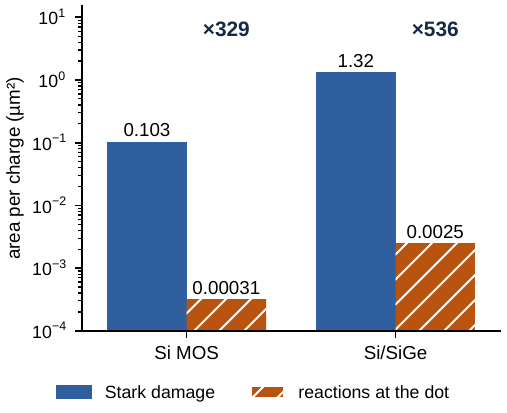}
  \caption{Damage area per charge for the Stark effect (a single charge pushes the qubit over $10^{-4}$) and for reactions at the dot (a carrier arrives within the encounter radius). The budget of $10^{-4}$ is the example used throughout. Since the Stark area grows as the budget decreases, the separation is larger for smaller budgets, and it remains at least a factor of 56 (\SiMOS) and 160 (\SiGe) for budgets up to $10^{-2}$.}
  \label{fig:reactions}
\end{figure}

For $\Inf_*\leq10^{-2}$, the encounter area satisfies $\pi r_{\rm enc}^2/\Area(\Inf_*)\leq0.018$ in \SiMOS{} and $\leq0.0062$ in \SiGe{}. At $\Inf_*=10^{-4}$, the Stark damage area is larger than the encounter area by factors of \areaRatioMOS{} and \areaRatioSiGe{}, respectively (Fig.~\ref{fig:reactions}). For the parameters tested, carrier encounters predominantly occur within the Stark damage area; in \SiGe{}, less than 0.02\% of the encounter area lies outside it near the direction perpendicular to the micromagnet gradient. Neglecting these reactions therefore has little effect on the number of qubits above the threshold.

Transient electric fields from moving carriers are limited by the carrier transport times, with 99\% of carriers arriving within 0.8\,\textmu s. The full model also describes non-adiabatic valley excitation coherently. Spin--valley mixing near the valley hotspot requires charge within approximately 10~nm (\SiMOS) or 120~nm (\SiGe) of the dot, inside the region of strong Stark response. With valley splittings of 0.3--0.8~meV in \SiMOS~\cite{Yang2013} and approximately 100\,\textmu eV with a large spread in \SiGe~\cite{PaqueletWuetz2022}, the main exceptions are \SiGe{} dots whose valley splitting is within approximately 10\,\textmu eV of the Zeeman energy. The following comparison includes a test with spin--valley coupling enabled.

\subsection{Comparison of the full and reduced models}

\begin{figure}[!htb]
  \centering
  \includegraphics[width=\columnwidth]{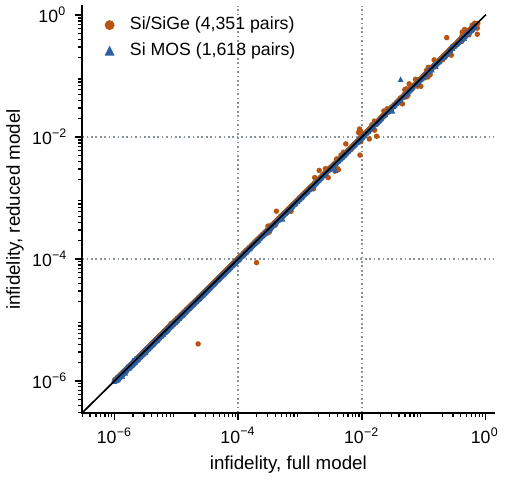}
  \caption{Infidelity in the full model against the reduced model, per event and device, for the 5{,}969 distinct pairs of the comparison (reduced-model infidelity of at least $10^{-6}$, plus the near-dot pairs). Dotted lines mark the example budget of $10^{-4}$ and the largest budget considered, $10^{-2}$; the agreement along the diagonal holds over the whole range.}
  \label{fig:fullvsreduced}
\end{figure}

The full and reduced models were compared for 5{,}969 event--device pairs. The calculated infidelities agree within 12\% for 99\% of these pairs (Fig.~\ref{fig:fullvsreduced}). At an infidelity threshold of $10^{-4}$, the models classify four pairs (0.07\%) differently, while their summed infidelities agree within 0.02\%. This comparison uses the bare-silicon field, carrier weight $w=20$, and valley dipole $d_{10}=0.1$~nm, with valley jumps and spin--valley coupling disabled.

Varying these choices leaves the conclusion unchanged for budgets up to $10^{-3}$. A valley dipole of up to 3~nm raises the infidelity of the near-dot pairs, which are already close to randomized, and leaves the others within 30\% (typically 0.1\%). Valley relaxation, at a rate growing as the fifth power of a field-dependent valley splitting, changes individual near-dot infidelities by up to three orders of magnitude, since the electron returns to the lower valley with a phase that depends on when it relaxes, but none falls below $7.5\times10^{-4}$; switched on for all pairs, it changes no classification at $10^{-6}$ or $10^{-4}$, none in \SiMOS{} at any budget, and 0.4\% of the \SiGe{} pairs at $10^{-2}$, all strongly valley driven. A spin--valley coupling of $10^{-4}$--$10^{-3}$ of the valley splitting mainly relaxes the undisturbed qubit, a background that belongs to the error budget of the idle device; after subtracting it, the infidelity caused by a strike changes by less than $10^{-5}$ or 1.5\%, whichever is larger, away from the dot.

\subsection{Carrier reconstruction}\label{app:reconstruction}

G4CMP follows one carrier in 20 with weight $w=20$, and placing all 20 at the recorded landing point would create artificial clusters. We therefore keep each recorded carrier that reaches the device face and add $w-1$ siblings, each starting at the recorded creation point and landing at a lateral displacement drawn from the simulated displacements of same-sign carriers created at a similar depth (14 depth bins). Independent sampling of the carrier landing positions neglects short-range correlations beyond those associated with the common creation point. Assigning the reconstructed carriers to the creation points of other same-sign carriers within each 662-keV strike changes the predicted times for 1\% of single qubits and of $d=7$ and $d=25$ patches by less than approximately 25\%.

An undownsampled 30-keV simulation of 1{,}028 strikes gives the same single-qubit time for \SiMOS{}, a 22\% longer time for \SiGe{}, and patch times within approximately 30\% of the reconstructed results. These differences are comparable to the statistical uncertainty of the latter two results.  Both checks used an error budget of $10^{-4}$.

\subsection{Simulated strikes and closed-form expressions}

\begin{figure*}[t]
  \centering
  \includegraphics[width=\textwidth]{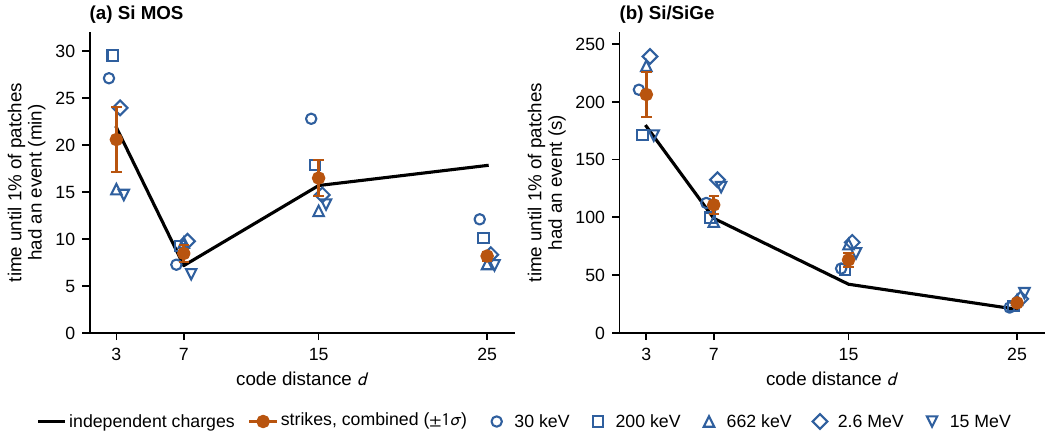}
  \caption{Time until more than $t(d)$ data qubits exceed $10^{-4}$ in 1\% of distance-$d$ patches (1\,\textmu s idle, ground level, indoor): accumulated reconstructed strikes at five gamma energies (open symbols) and combined over energies (filled, $\pm1\sigma$), compared with the independent-charge expression of Appendix~\ref{app:arealaw} (line). The budget of $10^{-4}$ places the \SiMOS{} patches in the single-charge regime for $d=3$ and 7 and in the multi-charge regime for $d=15$ and 25, so that both regimes are tested.}
  \label{fig:patchcheck}
\end{figure*}

Single-qubit statistics from accumulated reconstructed strikes, combined over all gamma energies, agree with the exact-area prediction of Eq.~\eqref{eq:Ixdef} to within 3\% (\SiMOS) and 8\% (\SiGe). The five energies are combined, each normalized to the full dose rate, so the ensemble is not weighted by a terrestrial spectrum; times for individual energies differ by up to $\pm$13\%, within the sampling noise of a single energy (\mcnoise) and the 12\% spread of $Y$, and the combined times have a statistical uncertainty of $\pm$4--5\% (bootstrap). Interpolation between logarithmically spaced checkpoints changes the \SiGe{} times by up to 5\%, and the repeated reuse of each simulated strike adds 1--2\%. For code patches (Fig.~\ref{fig:patchcheck}) we compare the strike times, combined over energies, with the independent-charge expression of Appendix~\ref{app:arealaw}. At $\Inf_*=10^{-4}$, a single charge affects an average of approximately five \SiMOS{} data qubits. Patches with $d=3$ and 7 occupy the single-charge regime, while those with $d=15$ and 25 typically require two and three charges, respectively. The modeled \SiGe{} patches occupy the single-charge regime at all considered distances. The times for individual energies scatter by 13--45\% and do not resolve finer differences. For \SiMOS{} the ratio of strike to formula times is 0.94$\pm$0.16, 1.18$\pm$0.13, and 1.05$\pm$0.12 for $d=3$, 7, and 15. At $d=25$ it is 0.46$\pm$0.03. Here the estimate assumes $j_*=3$ charges are needed, and a strike, whose charges spread over $\sim$0.3~mm, often places more than one of them within the patch ($A_\cup\approx14$\umsq), so that strikes cause events more frequently than independent charges would (part of the difference may also come from the use of the mean footprint in that estimate). In \SiGe, where a single charge suffices ($j_*=1$), the same clustering acts in the opposite direction: grouping charges into strikes lowers the probability that at least one lands near the patch, and strikes cause events 1.1--1.5 times later than the formula predicts. The patch times therefore depend on the simulated lateral spread of the carriers and on the reconstruction, in opposite directions for the two devices. The same pattern holds at a level of $10^{-2}$, where all \SiMOS{} distances require several charges ($m\approx0.9$): strikes cause events in $d=25$ patches \ratioMOSthr{} times sooner than independent charges in \SiMOS{} and \ratioSiGethr{} times later in \SiGe.

\subsection{Numerical checks}

The layered kernels reproduce the closed-form image results when all permittivities are equal, and the field summed in the full model agrees with the image-plane kernel for a static charge to $10^{-12}$. The propagators of the full model reproduce an exact solver to $\lesssim10^{-9}$, and the solver is tested against analytic solutions and independent implementations; the test suite is part of the code repository.

\subsection{Frequency record}

Reference~\cite{Record912days} lists, for each overnight data set, the qubits measured and the duration: 46 single-qubit data sets with a total of $\sim$780 qubit-hours, recorded in sessions of one to four interleaved qubits. Counting a jump once when it would appear in several qubits of a session (the union of the single-qubit areas, for qubit spacings of 90--150~nm), full retention predicts 9--10 jumps above 235~kHz for the reference coupling and trap plane, against three observed, one of which the authors attribute to a local origin. A change beyond 7~MHz within at least one of the 16 stable periods becomes 95\% probable at $\kappa\approx0.3$ for a single qubit and already at $\kappa\approx0.1$ if all six qubits of the device are counted. Both estimates scale with the device and the environment as in Eq.~\eqref{eq:Njumps}.

\subsection{Substrate losses}

We use the phenomenological loss parameters of Ref.~\cite{Wilen2021}, consisting of a free-carrier fraction of 0.2 and a trapping length of 300\,\textmu m. They leave a fraction $\kappa=$ \kappaval{} of the charge, depending on gamma energy. Single-qubit times grow by factors of 18--29, equal to $1/\kappa$ within $\pm$10\% at every energy and for both devices. Times for $d=25$ patches grow by factors of 15--55, equal to $1/\kappa$ only within a factor of 2, because the losses also change the number of charges each strike leaves, and patches are sensitive to this clustering.

\section{Comparison with radiation effects in conventional electronics}\label{app:electronics}

\begin{table*}[t]
\centering
\caption{Comparison of radiation effects in conventional electronics and spin-qubit devices.}
\label{tab:electronics}
\small
\setlength{\tabcolsep}{4pt}
\renewcommand{\arraystretch}{1.10}
\begin{ruledtabular}
\begin{tabular}{p{.205\linewidth}p{.235\linewidth}p{.315\linewidth}p{.15\linewidth}}
\raggedright Effect in electronics & \raggedright Effect on spin qubits & \raggedright Scope of the comparison & \raggedright Discussion\par \tabularnewline \hline
\raggedright Total ionizing dose & \raggedright Trapped charge shifts the resonance frequency and dot potential. & \raggedright A frequency shift of a few kHz can affect the idle infidelity. Recalibration compensates a static offset. A charge-state change requires retuning. & \raggedright Secs.~\ref{sec:benchmarks} and \ref{sec:results}\par \tabularnewline
\raggedright Single-event upset or transient & \raggedright A single strike can shift the frequencies of several qubits. & \raggedright Charge collection at a circuit node occurs on a nanosecond scale. Trapped carriers can shift qubit frequencies until the next calibration. We exclude transient carrier and phonon effects. & \raggedright Secs.~\ref{sec:patches} and \ref{sec:chargestate}\par \tabularnewline
\raggedright Annealing & \raggedright Trapped charge may persist throughout a cooldown. & \raggedright We neglect thermal annealing at millikelvin temperatures. Warming the device can release trapped charge. & \raggedright Sec.~\ref{sec:chargestate}\par \tabularnewline
\raggedright Single-event burnout or latch-up & \raggedright No direct counterpart in the modeled qubit layer. & \raggedright The model excludes the large currents and fields associated with burnout. Impurity ionization can occur at lower fields. & \raggedright Appendix~\ref{app:electronics}\par \tabularnewline
\raggedright Displacement damage & \raggedright Lattice defects can introduce charge traps, noise, and local strain. & \raggedright These defects reduce carrier lifetimes in conventional devices. We omit displacement damage from the transport calculations. & \raggedright Sec.~\ref{sec:orbit} and Appendix~\ref{app:electronics}\par \tabularnewline
\end{tabular}
\end{ruledtabular}
\end{table*}

\subsection{Common physics and different sensitivity}

Table~\ref{tab:electronics} summarizes the corresponding radiation effects in the two classes of devices.

In MOS electronics, holes trapped in gate and field oxides and the buildup of interface traps shift threshold voltages and increase leakage currents~\cite{Oldham2003}. A transistor may fail to meet its specifications after a threshold-voltage shift of tens to hundreds of millivolts. In a spin qubit, the field of a single charge trapped several hundred nanometers away can produce an infidelity of $10^{-4}$ during a 1\,\textmu s idle. Recalibration can compensate the frequency offset, while a change in the charge state requires retuning the dot (Sec.~\ref{sec:chargestate}).

\begin{figure}[!htb]
  \centering
  \includegraphics[width=\columnwidth]{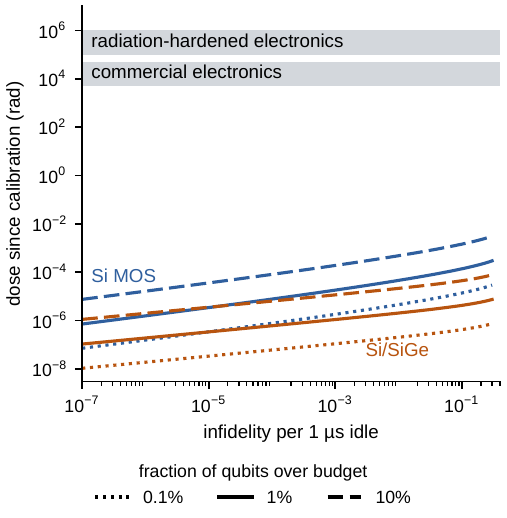}
  \caption{Threshold dose for a 1\,\textmu s idle compared with the total-dose tolerances of commercial (5--50~krad) and radiation-hardened electronics (0.1--1~Mrad)~\cite{Sinclair2013,JPLASIC}. The curves assume full retention, $Y=\Yval$~eV$^{-1}$, and the exact single-charge fields.}
  \label{fig:electronics}
\end{figure}

Figure~\ref{fig:electronics} compares the dose at which a given fraction of qubits exceeds a specified infidelity between calibrations with the dose at which conventional electronics cease to meet their specifications. For $\Inf_*=10^{-4}$, the commercial and radiation-hardened electronics tolerances exceed $D_{1\%}$ by factors of $6\times10^8$ to $2\times10^{12}$~\cite{Sinclair2013,JPLASIC}. The ratio exceeds $10^6$ throughout the range shown. For a fixed carrier yield and retention fraction, changing the dose rate changes the exposure time needed to reach each threshold by the same factor (Sec.~\ref{sec:orbit}).

\subsection{Carrier multiplication and displacement damage}

In high-voltage power devices, the column of charge produced by a heavy ion can trigger avalanche multiplication and single-event burnout~\cite{Quinones2026}. The qubit layer considered here operates at much lower fields and currents. At millikelvin temperatures, however, carriers accelerated by an electric field can ionize shallow impurities in silicon ($E_b\approx45$~meV for P or B). If the additional carriers reach the device face, they increase the arrival yield $Y$. For a carrier with mean free path $\ell$ drifting a distance $L$ in a field $E$, we estimate the multiplication factor for an impurity density $N_D$ and ionization cross section $\sigma_I\simeq\pi a_B^2\approx2\times10^{-17}$~m$^2$ ($a_B\approx2.5$~nm~\cite{KohnLuttinger1955}) as
\begin{equation}
M\simeq1+N_D\,\sigma_I\,L\,e^{-E_c/E},\qquad E_c=\frac{E_b}{e\ell},
\label{eq:multiplication}
\end{equation}
for $M-1\ll1$. Measurements in lightly doped silicon give critical fields of $\sim8\times10^4$~V/m below 25--30~K~\cite{Qing2015} and $\sim2.4\times10^5$~V/m at 8~K~\cite{Park2020}. Neither measurement extends to millikelvin temperatures. We use $E_c\approx10^5$~V/m as an estimate.

Under the gates, the high-field region is only $L\sim100$~nm thick. For $N_D=10^{15}$~cm$^{-3}$, Eq.~\eqref{eq:multiplication} gives $M-1\lesssim2\times10^{-3}$ even for $E>E_c$. Across the 0.35~mm substrate, $N_D\sigma_I L\approx0.7$--7 for $N_D=10^{14}$--$10^{15}$~cm$^{-3}$. Multiplication is negligible in this estimate when $N_D\sigma_I L\exp(-E_c/E)\ll1$. As the bulk field approaches $E_c$, the small-multiplication approximation can break down. Measurements of impurity ionization at millikelvin temperatures would be needed to assess this regime in a biased substrate.

Protons, neutrons, and heavy ions also displace silicon atoms, leaving vacancies, interstitials, and defect clusters~\cite{Srour2003}. In orbit these effects would add new traps, charge-noise sources, and local strain near the dots. The resulting defects may persist after warming the chip. These effects warrant further study alongside the proton and heavy-ion transport of Sec.~\ref{sec:orbit}.

\subsection{Radiation-hardening strategies}

Reducing the number of carriers that reach the dots increases the threshold dose [Eq.~\eqref{eq:Dx}]. The mean energy per electron--hole pair follows Klein's rule, $E_{\rm pair}\simeq\tfrac{14}{5}E_g+r\hbar\omega_R$ with $r\hbar\omega_R\approx0.5$--1~eV~\cite{Klein1968}; in silicon it is 3.62~eV at room temperature and about 3.7~eV near 5~K~\cite{Canali1972}. A wider-gap host gives fewer carriers per unit dose, $Y\propto1/E_{\rm pair}$. If an insulating layer blocks transport from the substrate, only carriers generated in the active layer reach the device face. For uniform energy deposition, the number of arrivals per unit dose could then decrease in proportion to the active layer thickness ($\sim3\times10^{-4}$ for 100~nm on 0.35~mm). Charge trapped in the buried oxide is itself a known TID problem in silicon-on-insulator electronics, however, and would act on the qubits from below, so the net benefit needs a device-specific calculation.

\onecolumngrid\twocolumngrid
\bibliography{ref}

\end{document}

%% file: numbers.tex
\newcommand{\urad}{\,\text{\textmu rad}}
\newcommand{\umsq}{\,\text{\textmu m}\ensuremath{^2}}

\newcommand{\azval}{4.5}            
\newcommand{\azrange}{2.6--6.0}     
\newcommand{\axval}{561}            
\newcommand{\Yval}{0.245}           
\newcommand{\pairsperkeV}{262}
\newcommand{\doseground}{0.20}      
\newcommand{\ndotground}{2.5}       
\newcommand{\Istar}{10^{-4}}        

\newcommand{\rcMOS}{55}             
\newcommand{\rcSiGe}{297}           
\newcommand{\rcMOSnear}{39}         
\newcommand{\rcSiGenear}{282}       
\newcommand{\RzMOS}{181}            
\newcommand{\RzSiGe}{741}           
\newcommand{\AxMOS}{0.103}          
\newcommand{\AxSiGe}{1.32}          

\newcommand{\DoneMOS}{7.8}          
\newcommand{\DoneSiGe}{0.61}        

\newcommand{\tqubitMOS}{57\,min}        
\newcommand{\tqubitSiGe}{4.7\,min}      
\newcommand{\tpatchSiGeA}{26\,s}\newcommand{\tpatchSiGeB}{31\,s}\newcommand{\tpatchSiGeC}{38\,s}
\newcommand{\tpatchMOSA}{8\,min}\newcommand{\tpatchMOSB}{38\,min}\newcommand{\tpatchMOSC}{2.7\,h}

\newcommand{\tpatchMOSlossA}{4.6\,h}\newcommand{\tpatchMOSlossB}{18\,h}\newcommand{\tpatchMOSlossC}{3.0\,days}
\newcommand{\tpatchSiGelossA}{9\,min}\newcommand{\tpatchSiGelossB}{10\,min}\newcommand{\tpatchSiGelossC}{13\,min}
\newcommand{\ratioMOSthr}{2.0}          
\newcommand{\ratioSiGethr}{1.5}
\newcommand{\mcnoise}{8--12\%}          
\newcommand{\tcsMOS}{15\,h}              
\newcommand{\tcsSiGe}{6.6\,h}
\newcommand{\tpermMOS}{56\,days}         
\newcommand{\tpermSiGe}{25\,days}

\newcommand{\kappaval}{3.4--5.2\%}
\newcommand{\lossfactor}{15--55}

\newcommand{\areaRatioMOS}{329}
\newcommand{\areaRatioSiGe}{536}

\newcommand{\dJthr}{1.4\%}